\documentclass[pre, reprint, superscriptaddress, amsmath, amssymb, aps]{revtex4-2}

\usepackage{graphicx}
\usepackage{dcolumn}
\usepackage{bm}
\usepackage{booktabs}

\usepackage[T1]{fontenc}   
\usepackage{lmodern}
\usepackage{keyval}
\makeatletter
\providecommand{\pickup@font}{}
\makeatother

\usepackage[english]{babel}
\newcommand{\hyph}{\babelhyphen{hard}}

\usepackage[protrusion=true,expansion=true]{microtype}
\microtypesetup{activate=true}

\usepackage[normalem]{ulem}
\usepackage{soul}
\usepackage{xcolor}
\usepackage{kotex}
\usepackage{hyperref}
\usepackage{cleveref}
\usepackage{comment}
\usepackage{mathtools}

\newcommand{\kc}{\kappa_c}
\newcommand{\kuu}{\kappa_{uu}}
\newcommand{\kuw}{\kappa_{uw}}
\newcommand{\kwu}{\kappa_{wu}}
\newcommand{\kww}{\kappa_{ww}}
\newcommand{\kv}{\kappa_{v}}
\newcommand{\sta}[1]{\mathrm{#1}}   
\newcommand{\hsp}{h^{**}}
\newcommand{\Amat}{\mathcal{A}}
\newcommand{\Bin}{\mathrm{Bin}}

\usepackage{bibunits}
\usepackage{etoolbox}
\makeatletter
\let\NAT@sort\z@
\let\NAT@cmprs\@ne
\renewcommand{\@bibunitname}{\jobname-\the\@bibunitauxcnt}
\AtBeginDocument{%
  \let\auto@bib\@empty
  \let\auto@bib@innerbib\@empty
}
\newcommand{\SetBibliographyUnit}[2]{%
  \def\@extra@b@citeb{#1}%
  \def\@extra@binfo{#1}%
  \renewcommand{\citenumfont}[1]{#2##1}%
  \renewcommand{\bibnumfmt}[1]{[#2##1]}%
}
\patchcmd{\NAT@bibsetnum}{LastBibItem}{LastBibItem\@extra@b@citeb}{}%
  {\PackageError{polarvoter}{Cannot separate bibliography label widths}{}}
\patchcmd{\endthebibliography}{LastBibItem}{LastBibItem\@extra@b@citeb}{}%
  {\PackageError{polarvoter}{Cannot separate final bibliography labels}{}}
\makeatother
\begin{document}

\title{A Polar Voter Model: A Third Faction Reshapes Collective Opinion}

\author{Cook Hyun Kim}
\affiliation{CCSS, KI for Grid Modernization, Korea Institute of Energy Technology, Naju, Jeonnam\hyph{}Gwangju 58330, Korea}
\date{\today}

\begin{abstract}
Societies divided into two opposing camps often contain a third faction, such as moderates or independents. Here, we introduce a polar voter model with two poles (the opposing camps) and a center (the third faction); each voter prefers neighbors of the same faction (homophily), misperceives the opinions of neighbors, and adopts the majority of the perceived opinions. Under reciprocal coupling, in which the center and the poles follow each other, the center promotes consensus over polarization. Under nonreciprocal coupling, in which the center follows the poles while the poles oppose the center, the transition to consensus changes from continuous to discontinuous and then becomes oscillatory as the center follows its own members more closely. At strong homophily, the center also stabilizes two new states, in which the center opposes the consensus of the poles or sides with one pole. Thus, whether a society reaches consensus, polarizes, or oscillates depends on how the three factions perceive one another.
\end{abstract}

\maketitle

\begin{bibunit}[apsrev4-2]
\SetBibliographyUnit{.main}{}

\section{Introduction}
\label{sec:intro}
Political polarization has grown in many democracies and weakens trust and cooperation in society~\cite{iyengar2019affective,mccoy2018polarization,finkel2020sectarianism,levin2021polarization}. Proposed explanations include homophily (the preference for contacts within the same group)~\cite{mcpherson2001homophily,cinelli2021echo} and misperception (the biased perception of the opinions of other groups)~\cite{bursztyn2022misperceptions,levendusky2016misperceptions,ahler2018parties}. Societies, however, rarely consist of two opposing camps only: moderates, independents, or a third party form a third faction~\cite{klar2016independent,wagner2021multiparty,fowler2023moderates}. Because the third faction interacts with the two camps, a model of opinion formation must include the third faction~\cite{vazquez2003constrained,marvel2012moderation,balenzuela2015undecided}.

Here, we introduce a polar voter model, in which two pole factions (the poles) and a center faction (the center) represent the two camps and the third faction, respectively. The model builds on the statistical physics of opinion dynamics~\cite{castellano2009social,flache2017models,redner2019review,jedrzejewski2019review,jusup2022social,starnini2026opinion}: each voter holds a binary opinion, as in the voter model~\cite{clifford1973competition,holley1975voter}, and adopts the majority of the perceived opinions of the neighbors, as in majority\hyph{}rule models~\cite{oliveira1992majority,galam2002minority,krapivsky2003majority}. Each voter belongs to one faction, draws neighbors preferentially from the same faction (homophily)~\cite{axelrod1997dissemination,holme2006coevolution,baumann2020echo}, and perceives the opinion of a neighbor correctly only with a probability called the fidelity (misperception)~\cite{lee2019perception}. The fidelity depends on the factions of the voter and of the neighbor, and the voter follows, ignores, or opposes the faction of the neighbor, depending on the fidelity~\cite{galam2004contrarian,hong2011conformist}. The polar voter model thus allows three forms of coupling between the center and the poles: no coupling, reciprocal coupling, and nonreciprocal coupling~\cite{you2020nonreciprocity,saha2020scalar,fruchart2021nonreciprocal,avni2025nonreciprocal}.

Using mean\hyph{}field theory (MFT), we show that the coupling determines the phase transitions out of the disordered state, in which the two opinions are balanced in every faction. With increasing homophily, the transitions lead to consensus, polarization, and oscillation, in which the two poles share one opinion, hold opposite opinions, and alternate between the two opinions, respectively. When the center and the poles ignore each other (no coupling), the consensus and polarization transitions are continuous, as in a society of two camps. When the center and the poles follow each other (reciprocal coupling), the center promotes consensus over polarization. When the center follows the poles and the poles oppose the center (nonreciprocal coupling), the consensus transition changes from continuous to discontinuous and then becomes oscillatory as the fidelity among center voters increases; the continuous and discontinuous transition lines meet at a tricritical point (TP), as the phase diagrams of Fig.~\ref{fig:phase} show. At strong homophily, the center also stabilizes two new states, in which the center opposes the consensus of the poles and sides with one pole, respectively. Monte Carlo (MC) simulations support the MFT, and a Langevin equation reproduces the fluctuations in finite systems. Thus, whether a society reaches consensus, polarizes, or oscillates depends on how the three factions perceive one another.

\section{Model}
\label{sec:model}
\subsection{Update rule}
\label{sec:update}

The system contains $N$ voters in three factions $g\in\{+,0,-\}$ of $N/3$ voters each, where $\pm$ and $0$ represent the two pole factions and the center faction, respectively. The faction of each voter is fixed. Each voter $i$ holds an opinion $\sigma_i\in\{+1,-1\}$. The $k=4$ neighbors of a voter are redrawn at random at each update (annealed neighborhoods). Each update proceeds in three stages:
\begin{enumerate}
\item[(i)] Select a voter $i$ uniformly at random. Let $g$ denote the faction of voter $i$.
\item[(ii)] Draw the $k$ neighbors. Each neighbor belongs to faction $g$ with probability $a=(1+2h)/3$ and to each of the two other factions with probability $b=(1-h)/3$, where $h\in[0,1]$ is the homophily. Within a faction, the neighbor is chosen uniformly at random.
\item[(iii)] Voter $i$ perceives the opinion of a neighbor in faction $g'$ correctly with probability $\pi_{gg'}$ and inverted otherwise. Voter $i$ then adopts the majority of the four perceived opinions and breaks a $2{:}2$ tie at random.
\end{enumerate}

\subsection{Fidelities and coupling}
\label{sec:fidelity}

Stages (ii) and (iii) implement homophily and misperception, respectively. The homophily $h$ interpolates between random mixing ($h=0$) and complete segregation ($h=1$)~\cite{mcpherson2001homophily}. The fidelities $\pi_{gg'}$ are
\begin{align}
\pi=\begin{pmatrix}\pi_{++}&\pi_{+0}&\pi_{+-}\\ \pi_{0+}&\pi_{00}&\pi_{0-}\\ \pi_{-+}&\pi_{-0}&\pi_{--}\end{pmatrix}
=\begin{pmatrix}1&q&p\\ r&s&r\\ p&q&1\end{pmatrix}.
\label{eq:perception}
\end{align}
A pole voter perceives the opinions of the same pole, the opposite pole, and the center with fidelities $1$, $p$, and $q$, respectively. A center voter perceives the opinions of either pole and of the center with fidelities $r$ and $s$, respectively. On average, the perceived opinion equals the actual opinion multiplied by $2\pi_{gg'}-1$. The factor $2\pi_{gg'}-1$ sets the coupling of faction $g$ to faction $g'$: for a positive, zero, and negative coupling, a voter in faction $g$ follows, ignores, and opposes faction $g'$, respectively. For $p<1/2$, the poles are antagonistic: each pole perceives the opposite pole as holding the opposite opinion~\cite{iyengar2019affective,ahler2018parties}.

The pair $(q,r)$ sets the coupling between the poles and the center. We distinguish
\begin{align}
\begin{alignedat}{2}
&\text{no coupling:}&\quad&q=r=1/2,\\
&\text{reciprocal:}&\quad&(2q-1)(2r-1)>0,\\
&\text{nonreciprocal:}&\quad&(2q-1)(2r-1)<0.
\end{alignedat}
\label{eq:coupling}
\end{align}
Without the coupling, the center and the poles ignore each other. Under reciprocal coupling, the center and the poles follow each other or oppose each other. Under nonreciprocal coupling, the center follows the poles and the poles oppose the center, or vice versa. Reciprocity refers to the signs of the two couplings, not to the magnitudes.

We use nine parameter sets, S1\babelhyphen{--}S9 (Table~\ref{tab:sets}), and vary $h$. Sets S1 and S2, S3\babelhyphen{--}S5, and S6\babelhyphen{--}S9 represent reciprocal coupling ($q=r=0.75$), antagonistic poles ($p\le0.25$), and nonreciprocal coupling ($q=0.1$, $r=0.9$), respectively. Sets S6\babelhyphen{--}S9 differ only in $s$.

\begin{figure*}[t]
\includegraphics[width=\textwidth]{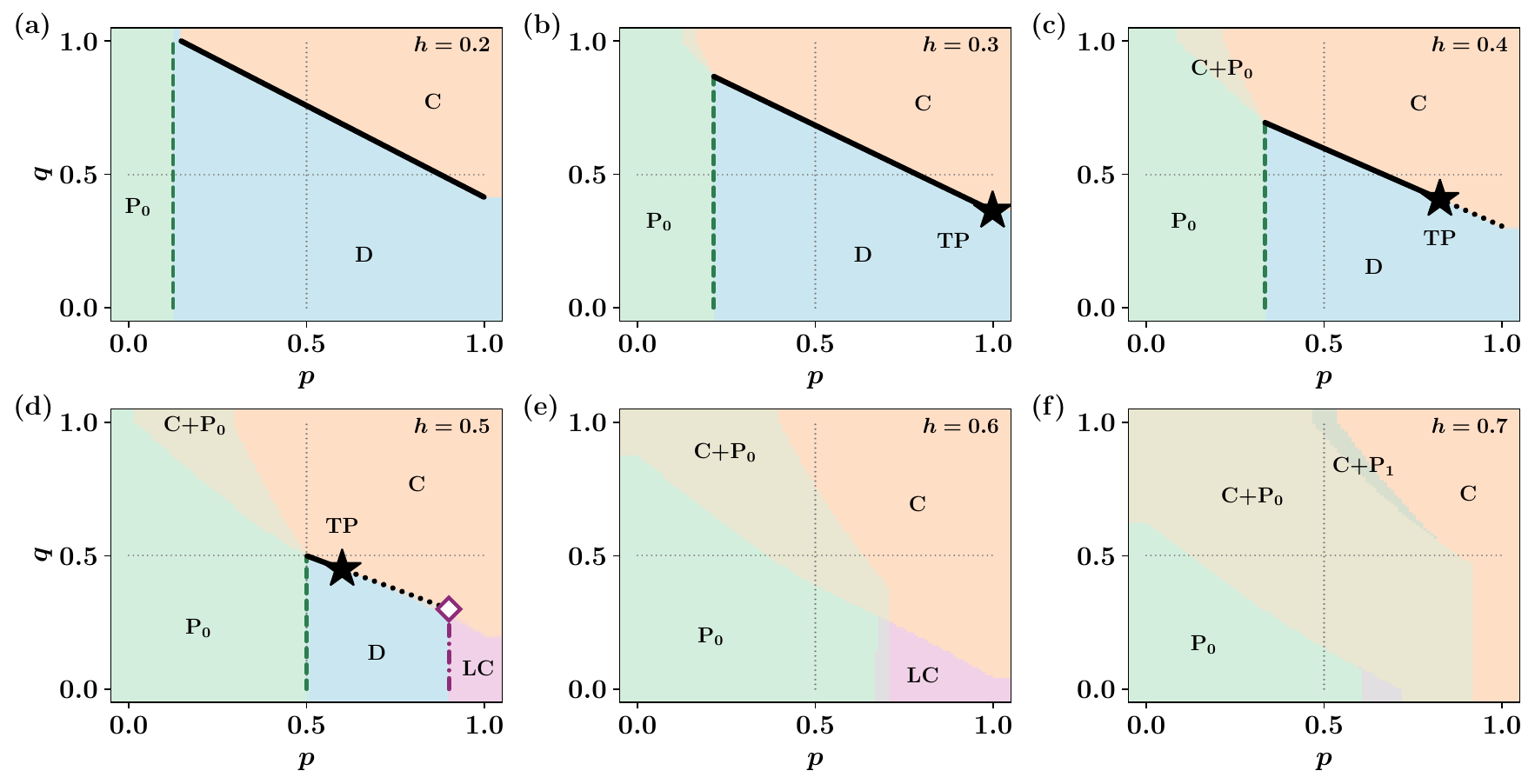}
\caption{Mean\hyph{}field phase diagrams in the $(p,q)$ plane for $r=s=0.9$ and (a) $h=0.2$, (b) $0.3$, (c) $0.4$, (d) $0.5$, (e) $0.6$, and (f) $0.7$. Colors show the states reached from four initial conditions (up, polarized, anti\hyph{}aligned, and random; see the Supplemental Material) on a $101\times101$ grid. In mixed regions, such as C+$\sta{P}_0$ and C+$\sta{P}_1$, two states coexist. Green dashed, black solid, black dotted, and purple dash\hyph{}dotted lines mark the continuous D$\to\sta{P}_0$ transition (polarization line, Eq.~\eqref{eq:pol_line}); the continuous D$\to$C transition (consensus line, Eq.~\eqref{eq:realline}, with $\ell_3>0$); the discontinuous D$\to$C transition (consensus line with $\ell_3<0$); and the oscillatory D$\to$LC transition (Hopf line, Eq.~\eqref{eq:hopf_line}), respectively. The star and the open diamond mark the tricritical point (TP), Eq.~\eqref{eq:tp}, and the Bogdanov\babelhyphen{--}Takens (BT) point, respectively. Gray dotted lines mark $p=1/2$, where the poles ignore the opposite pole, and $q=1/2$, where the poles ignore the center.}
\label{fig:phase}
\end{figure*}

\begin{table}[b]
\caption{Parameter sets. The coupling is reciprocal (R) or nonreciprocal (N), Eq.~\eqref{eq:coupling}. The last column gives the mean\hyph{}field transition out of D with increasing $h$.}
\label{tab:sets}
\begin{ruledtabular}
\begin{tabular}{lccc}
Set & $(p,q,r,s)$ & coupling & transition out of D\\
\colrule
S1 & $(0.75,0.75,0.75,0.75)$ & R & D$\to$C, continuous\\
S2 & $(0.5,0.75,0.75,0.75)$ & R & D$\to$C, continuous\\
S3 & $(0.25,0.75,0.75,0.75)$ & R & D$\to\sta{P}_0$, continuous\\
S4 & $(0.1,0.9,0.9,0.9)$ & R & D$\to\sta{P}_0$, continuous\\
S5 & $(0.25,0.75,0.25,0.75)$ & N & D$\to\sta{P}_0$, continuous\\
S6 & $(0.9,0.1,0.9,0.75)$ & N & D$\to$C, continuous\\
S7 & $(0.9,0.1,0.9,0.832)$ & N & D$\to$C, tricritical\\
S8 & $(0.9,0.1,0.9,0.85)$ & N & D$\to$C, discontinuous\\
S9 & $(0.9,0.1,0.9,0.9)$ & N & D$\to$LC, oscillatory\\
\end{tabular}
\end{ruledtabular}
\end{table}

\section{Mean-field solution}
\label{sec:mft}
\subsection{Rate equations}
\label{sec:rate}

Annealed neighborhoods permit a mean\hyph{}field description for large $N$~\cite{vankampen2007stochastic,gardiner2009stochastic,kurtz1970ode}. Let $m_g$ denote the mean opinion of faction $g$ (the faction opinion), and let $W_{gg'}$ denote the probability that a neighbor of a voter in faction $g$ belongs to faction $g'$, with $W_{gg}=a$ and $W_{gg'}=b$ for $g'\neq g$. A neighbor in faction $g'$ holds opinion $\pm1$ with probability $(1\pm m_{g'})/2$, and the voter perceives the opinion correctly with probability $\pi_{gg'}$. The perceived opinion of a neighbor is therefore $+1$ with probability
\begin{align}
\rho_g&=\sum_{g'}W_{gg'}\Bigl[\pi_{gg'}\frac{1+m_{g'}}{2}+(1-\pi_{gg'})\frac{1-m_{g'}}{2}\Bigr]
\nonumber\\
&=\frac{1+x_g}{2},
\label{eq:rho}
\end{align}
where the mean perceived opinion of a neighbor is
\begin{align}
x_g=\sum_{g'}K_{gg'}m_{g'},\qquad K_{gg'}=W_{gg'}(2\pi_{gg'}-1).
\label{eq:K}
\end{align}
With $P=2p-1$, $Q=2q-1$, $R=2r-1$, and $S=2s-1$, the coupling matrix is
\begin{align}
K=\begin{pmatrix}a&bQ&bP\\ bR&aS&bR\\ bP&bQ&a\end{pmatrix}.
\label{eq:Kmatrix}
\end{align}

For large $N$, the four neighbors are independent, so the probability that $j$ of the four neighbors have the perceived opinion $+1$ is the binomial distribution $\Bin(j;4,\rho_g)\equiv\binom{4}{j}\rho_g^{j}(1-\rho_g)^{4-j}$. According to stage (iii), the voter then adopts opinion $+1$ with probability $\omega(j)=1$, $1/2$, and $0$ for $j>2$, $j=2$, and $j<2$, respectively. Summing over $j$ gives the probability that the voter adopts opinion $+1$,
\begin{align}
\Psi_g&=\sum_{j=0}^{4}\Bin(j;4,\rho_g)\,\omega(j)
\nonumber\\
&=3\rho_g^2-2\rho_g^3=\frac{1+F(x_g)}{2},
\label{eq:Psi}
\end{align}
where
\begin{align}
F(x)=\frac{3x-x^3}{2}.
\label{eq:F}
\end{align}
An update overwrites the opinion of the selected voter, and the mean post\hyph{}update opinion is $2\Psi_g-1=F(x_g)$. With time measured in sweeps of $N$ updates, the faction opinions obey the rate equations
\begin{align}
\dot m_g=-m_g+F(x_g).
\label{eq:mft}
\end{align}

\subsection{Symmetry, states, and sectors}
\label{sec:states}

Equation~\eqref{eq:mft} has a $\mathbb{Z}_2\times\mathbb{Z}_2$ symmetry under the global flip $m_g\to-m_g$ and under the pole exchange $m_+\leftrightarrow m_-$. Owing to the symmetry, Eq.~\eqref{eq:mft} has a symmetric fixed point, $m_g=0$, which we call the disordered state D. We measure the departure from D by
\begin{align}
u=\frac{m_++m_-}{2},\quad v=\frac{m_+-m_-}{2},\quad w=m_0,
\label{eq:uvw}
\end{align}
which are the pole consensus, the polarization, and the center opinion, respectively. The global opinion is $m=(2u+w)/3$. Besides D, we distinguish five states. In the consensus state C ($v=0$; $u$ and $w$ of equal sign), the poles and the center share one opinion. In the anti\hyph{}aligned state A ($v=0$; $u$ and $w$ of opposite sign), the center opposes the consensus of the poles. In the symmetric polarized state $\sta{P}_0$ ($v\neq0$, $u=w=0$), the poles hold opposite opinions, and the center is neutral. In the asymmetric polarized state $\sta{P}_1$ ($v\neq0$, $w\neq0$), the poles hold opposite opinions, and the center sides with one pole. In the limit\hyph{}cycle state LC ($v=0$), $u$ and $w$ oscillate. States A, $\sta{P}_1$, and LC have no counterpart in a society of two camps.

The symmetry yields two invariant subspaces: the $v$ sector ($u=w=0$) and the $(u,w)$ sector ($v=0$). In the $v$ sector, the polarization obeys
\begin{align}
\dot v=-v+F(\kv v),
\label{eq:vsector}
\end{align}
with the effective coupling $\kv=a-bP$. In the $(u,w)$ sector, the pole consensus and the center opinion obey
\begin{align}
\dot u&=-u+F(\kuu u+\kuw w),\nonumber\\
\dot w&=-w+F(\kwu u+\kww w),
\label{eq:uwsector}
\end{align}
with the effective couplings $\kuu=a+bP$, $\kuw=bQ$, $\kwu=2bR$, and $\kww=aS$.

\subsection{Linear stability and thresholds}
\label{sec:stability}

Linearizing Eqs.~\eqref{eq:vsector} and \eqref{eq:uwsector} around the state D gives the growth rates
\begin{align}
\lambda_v&=-1+\frac{\kv}{\kc},
\label{eq:lambda_v}\\
\lambda_\pm&=-1+\frac{\kuu+\kww\pm\sqrt{\Delta}}{2\kc},
\nonumber\\
\Delta&\equiv(\kuu-\kww)^2+4\kuw\kwu,
\label{eq:lambda}
\end{align}
where $\kc\equiv1/F'(0)=2/3$ is the critical coupling. For the parameter sets of Table~\ref{tab:sets}, D is stable at small $h$ and loses stability with increasing $h$ in three ways.

(i) Polarization: $\lambda_v=0$ on the polarization line
\begin{align}
\kv=\kc,
\label{eq:pol_line}
\end{align}
which defines the polarization threshold $h_P=2p/(1+2p)$. Because Eq.~\eqref{eq:vsector} is one\hyph{}dimensional with a negative cubic term, the D$\to\sta{P}_0$ transition is continuous.

(ii) Consensus: for $\Delta\ge0$, $\lambda_\pm$ are real, and $\lambda_+=0$ on the consensus line
\begin{align}
(\kuu-\kc)(\kww-\kc)=\kuw\kwu,
\label{eq:realline}
\end{align}
which defines the consensus threshold $h_c$.

(iii) Oscillation: for $\Delta<0$, $\lambda_\pm$ form a complex pair, and $\mathrm{Re}\,\lambda_\pm=0$ on the Hopf line
\begin{align}
\kuu+\kww=2\kc,
\label{eq:hopf_line}
\end{align}
which defines the Hopf point $h_H$. The condition $\Delta<0$ requires $\kuw\kwu=2b^2QR<0$: the oscillatory instability requires nonreciprocal coupling.

Equations~\eqref{eq:pol_line} and \eqref{eq:realline} depend differently on the center. Equation~\eqref{eq:pol_line} contains only $\kv=a-bP$, which is independent of $q$, $r$, and $s$: the center does not shift the polarization threshold. Equation~\eqref{eq:realline} contains the product $\kuw\kwu$, which depends on $q$ and $r$: for $\kww<\kc$, the center shifts the consensus threshold according to the sign of $\kuw\kwu$,
\begin{align}
\begin{alignedat}{3}
&\text{no coupling:}&\quad&\kuw\kwu=0,&\quad&\kuu=\kc,\\
&\text{reciprocal:}&\quad&\kuw\kwu>0,&\quad&\kuu<\kc,\\
&\text{nonreciprocal:}&\quad&\kuw\kwu<0,&\quad&\kuu>\kc,
\end{alignedat}
\label{eq:shift}
\end{align}
where the last column gives $\kuu$ at the consensus threshold. Relative to the consensus threshold without the coupling, the center lowers the consensus threshold under reciprocal coupling, acting as a bridge between the poles, and raises the consensus threshold under nonreciprocal coupling, acting as a frustrating agent. In S2 ($p=1/2$), $\kuu=\kv$, and consensus therefore sets in before polarization: the center promotes consensus over polarization.

\subsection{Type of the consensus transition}
\label{sec:type}

\begin{figure*}[t]
\includegraphics[width=1.0\textwidth]{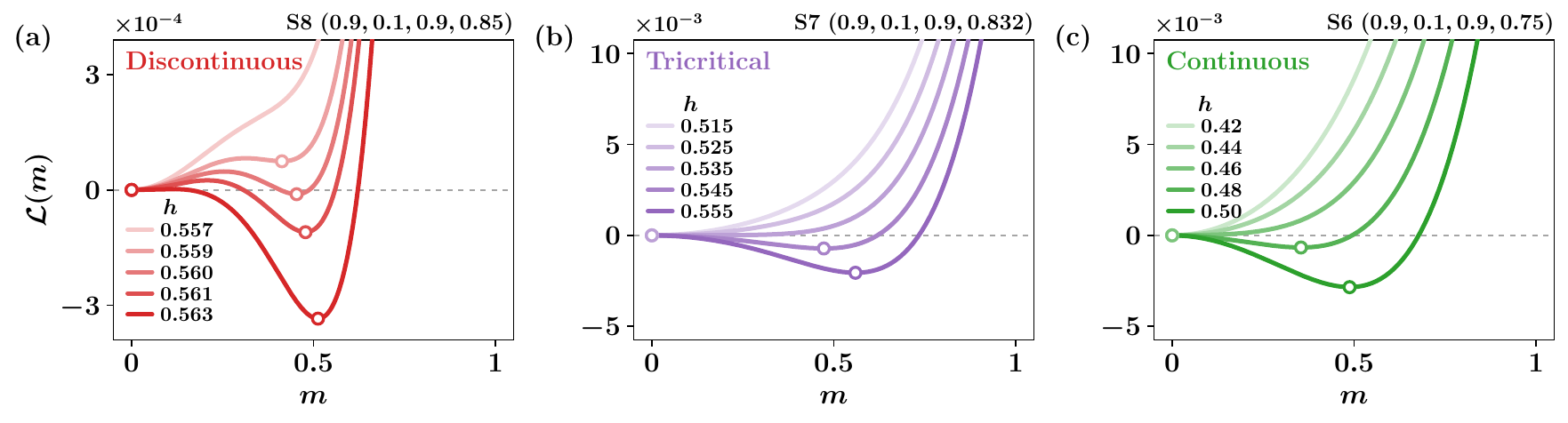}
\caption{Landscape of the effective potential $\mathcal{L}(m)$, obtained by integrating $G(u)$ of Eq.~\eqref{eq:G} along the center nullcline without truncation, for (a) S8 (discontinuous), (b) S7 (tricritical), and (c) S6 (continuous). Darker curves correspond to larger $h$, and circles mark the minima.}
\label{fig:landau}
\end{figure*}

To determine the type of the consensus transition, we construct an effective potential of a single variable, analogous to a Landau free energy. Because Eq.~\eqref{eq:uwsector} contains two variables, $u$ and $w$, we eliminate the center opinion $w$ and obtain a single equation for the pole consensus $u$. Solving the stationary condition for $w$, $w=F(\kwu u+\kww w)$, order by order in $u$ gives the center nullcline
\begin{align}
w(u)&=\zeta u+w_3u^3+O(u^5),
\nonumber\\
\zeta&=\frac{\kwu}{\kc-\kww},\qquad
w_3=-\frac{\kc^4\zeta^3}{2(\kc-\kww)}.
\label{eq:w_main}
\end{align}
Substituting $w(u)$ into the stationary condition for $u$, $u=F(\kuu u+\kuw w)$, yields
\begin{align}
G(u)&\equiv u-F\bigl(\kuu u+\kuw w(u)\bigr)\nonumber\\
&=\ell_1u+\ell_3u^3+\ell_5u^5+O(u^7)=0.
\label{eq:G}
\end{align}
The global flip makes $w(u)$ and $G(u)$ odd in $u$. We define the effective potential by integrating $G(u)$~\cite{lawrie1984tricritical,goldenfeld2018lectures,jang2015ashkin,kim2024entropy,kim2026shy},
\begin{align}
\mathcal{L}\equiv\int G(u)\,du=\tfrac12\ell_1u^2+\tfrac14\ell_3u^4+\tfrac16\ell_5u^6+O(u^8).
\label{eq:landscape}
\end{align}
Figure~\ref{fig:landau} shows $\mathcal{L}$ as a function of the global opinion $m=[2u+w(u)]/3$. The fixed points of Eq.~\eqref{eq:uwsector} are extrema of $\mathcal{L}$, and the stable fixed points are local minima.

The two leading coefficients of $\mathcal{L}$ are
\begin{align}
\ell_1&=1-\frac{\kuu+\kuw\zeta}{\kc},
\label{eq:ell1}\\
\ell_3&=\frac{(\kuu+\kuw\zeta)^3}{2}-\frac{\kuw w_3}{\kc}.
\label{eq:ell3}
\end{align}
The condition $\ell_1=0$ reproduces Eq.~\eqref{eq:realline}, the consensus line: $\ell_1$ changes from positive to negative at $h_c$. In $\ell_3$, the first term arises from the saturation of the majority rule, and the second term, the center feedback, arises from the saturation of the center opinion.

On the consensus line, $\kuu+\kuw\zeta=\kc$, and Eq.~\eqref{eq:ell3} for $\ell_3$ reduces to
\begin{align}
\ell_3=\frac{\kc^3}{2}\left[1+\frac{\kuw\zeta^3}{\kc-\kww}\right].
\label{eq:ell}
\end{align}
For $\kww<\kc$, the center feedback, the second term of Eq.~\eqref{eq:ell}, has the sign of $\kuw\kwu$,
\begin{align}
\begin{alignedat}{3}
&\text{no coupling:}&\quad&\kuw\kwu=0,&\quad&\ell_3=\kc^3/2,\\
&\text{reciprocal:}&\quad&\kuw\kwu>0,&\quad&\ell_3>\kc^3/2,\\
&\text{nonreciprocal:}&\quad&\kuw\kwu<0,&\quad&\ell_3<\kc^3/2.
\end{alignedat}
\label{eq:ell_sign}
\end{align}

The sign of $\ell_3$ at $h_c$ determines the type of the consensus transition in three ways.

(i) Discontinuous transition: for
\begin{align}
\ell_3<0,
\label{eq:type_disc}
\end{align}
the leading term of $\mathcal{L}$ at $h_c$, $\ell_3u^4/4$, is negative. Two consensus minima appear at the spinodal point $\hsp<h_c$ and coexist with the disordered minimum at $m=0$ up to $h_c$, where the disordered minimum disappears [S8, Fig.~\ref{fig:landau}(a)]. At $\hsp$, the consensus minima satisfy the two conditions of a mean\hyph{}field spinodal point~\cite{binder1987firstorder},
\begin{align}
\frac{d\mathcal{L}}{du}=0,\qquad\frac{d^2\mathcal{L}}{du^2}=0.
\label{eq:spinodal}
\end{align}

(ii) Tricritical point: for
\begin{align}
\ell_3=0,
\label{eq:type_tp}
\end{align}
the leading term of $\mathcal{L}$ at $h_c$ is $\ell_5u^6/6$ with $\ell_5>0$ [see the Supplemental Material (SM)~\cite{SM}]. The discontinuous and continuous transition lines meet at the TP, and a single minimum of $\mathcal{L}$ moves continuously away from $m=0$ at $h_c$ [S7, Fig.~\ref{fig:landau}(b)].

(iii) Continuous transition: for
\begin{align}
\ell_3>0,
\label{eq:type_cont}
\end{align}
the leading term of $\mathcal{L}$ at $h_c$, $\ell_3u^4/4$, is positive. A single minimum of $\mathcal{L}$ again moves continuously away from $m=0$ at $h_c$ [S6, Fig.~\ref{fig:landau}(c)].

Because $\ell_3>0$ without the coupling and under reciprocal coupling, the discontinuous transition and the TP require nonreciprocal coupling, like the oscillatory instability. With Eq.~\eqref{eq:ell}, Eq.~\eqref{eq:type_tp} becomes
\begin{align}
8b^4(2q-1)(2r-1)^3=-\bigl[\kc-a(2s-1)\bigr]^4.
\label{eq:tp}
\end{align}
For $(p,q,r)=(0.9,0.1,0.9)$, Eqs.~\eqref{eq:realline} and \eqref{eq:tp} locate the TP at $s_t\simeq0.832$ and $h_t\simeq0.535$.

The leading terms of $\mathcal{L}$ also determine the order\hyph{}parameter exponent $\beta$, defined by $|m|\propto(h-h_c)^{\beta}$. Balancing $\ell_1u^2$ against $\ell_3u^4$ on the continuous transition line and against $\ell_5u^6$ at the TP gives $\beta=1/2$ and $1/4$, respectively. Numerical solutions of Eq.~\eqref{eq:mft} confirm the two exponents (see the SM).

\subsection{Opinion cycles}
\label{sec:cycles}

Instability (iii) leads from D to the limit\hyph{}cycle state LC. Along the limit cycle, the center follows the poles with a delay, and the poles oppose the center; the system therefore alternates between consensus on $+1$ and consensus on $-1$. In S9, the limit cycle exists for $h_H<h<h_{\mathit{SN}}$ and is bounded by two bifurcations.

(i) Onset: at the Hopf point $h_H$, the oscillation sets in with the angular frequency $\omega=\sqrt{-\Delta}/(2\kc)$ through a supercritical Hopf bifurcation. The oscillation amplitude $u_{\max}$, the maximum of $u$ along the limit cycle, grows as
\begin{align}
u_{\max}\propto(h-h_H)^{1/2}.
\label{eq:lc_amp}
\end{align}

(ii) End: at the saddle\hyph{}node point $h_{\mathit{SN}}$, a stable consensus fixed point and a saddle appear as a pair on the limit cycle for each sign of the consensus, through saddle\hyph{}node bifurcations on an invariant circle (SNIC)~\cite{kuznetsov2004elements,strogatz2015nonlinear}. As $h\to h_{\mathit{SN}}$ from below, the trajectory slows down where the two pairs appear, and the period $T$ of the limit cycle therefore diverges as
\begin{align}
T\propto(h_{\mathit{SN}}-h)^{-1/2}.
\label{eq:lc_period}
\end{align}
Above $h_{\mathit{SN}}$, the two pairs break the limit cycle, and the system stays in C. Numerical solutions of Eq.~\eqref{eq:mft} confirm Eqs.~\eqref{eq:lc_amp} and \eqref{eq:lc_period} (see the SM).

For $(p,q,r)=(0.9,0.1,0.9)$, the Hopf line ends on the consensus line in the $(s,h)$ plane at the Bogdanov\babelhyphen{--}Takens (BT) point $(s_{\mathit{BT}},h_{\mathit{BT}})$, where $\lambda_+=\lambda_-=0$~\cite{kuznetsov2004elements}. The fidelity $s$ among center voters thus separates three regimes of the consensus transition,
\begin{align}
\begin{alignedat}{3}
&\text{continuous:}&\quad&s<s_t&\quad&\text{(S6)},\\
&\text{discontinuous:}&\quad&s_t<s<s_{\mathit{BT}}&\quad&\text{(S8)},\\
&\text{oscillatory:}&\quad&s>s_{\mathit{BT}}&\quad&\text{(S9)}.
\end{alignedat}
\label{eq:regimes}
\end{align}
A larger $s$ brings $\kww$ closer to $\kc$: the response of the center to the poles, $\zeta=\kwu/(\kc-\kww)$, increases, which makes $\ell_3$ negative for $s>s_t$, and the relaxation rate of the center opinion, $1-\kww/\kc$, decreases, which makes the consensus transition oscillatory for $s>s_{\mathit{BT}}$.

\subsection{Phase diagram}
\label{sec:phase}

Figure~\ref{fig:phase} shows the mean\hyph{}field phase diagram in the $(p,q)$ plane for $r=s=0.9$ and six values of $h$. For $r=0.9$, the coupling is reciprocal for $q>1/2$ and nonreciprocal for $q<1/2$. The three instabilities of Sec.~\ref{sec:stability} appear as three lines.

(i) Polarization line [Eq.~\eqref{eq:pol_line}]: the line is vertical, because Eq.~\eqref{eq:pol_line} is independent of $q$, and separates $\sta{P}_0$ on the left from D on the right [Figs.~\ref{fig:phase}(a)--\ref{fig:phase}(d)]. The line moves to larger $p$ with increasing $h$.

(ii) Consensus line [Eq.~\eqref{eq:realline}]: the line separates D below from C above [Figs.~\ref{fig:phase}(a)--\ref{fig:phase}(d)]. At $h=0.2$, the consensus transition is continuous along the whole line [Fig.~\ref{fig:phase}(a)]. The TP enters the diagram at $h=0.3$ [Fig.~\ref{fig:phase}(b)] and, at $h=0.4$ and $0.5$, divides the consensus line into the continuous transition line at larger $q$ and the discontinuous transition line at smaller $q$ [Figs.~\ref{fig:phase}(c) and \ref{fig:phase}(d)].

(iii) Hopf line [Eq.~\eqref{eq:hopf_line}]: the line is vertical, because Eq.~\eqref{eq:hopf_line} is independent of $q$, and separates D on the left from LC on the right [Fig.~\ref{fig:phase}(d)]. The Hopf line ends on the consensus line at the BT point, and the region of LC persists at $h=0.6$ [Fig.~\ref{fig:phase}(e)].

In the reciprocal half $q>1/2$, the transitions out of D are continuous. The TP, the discontinuous transition line, and LC lie in the nonreciprocal half $q<1/2$.

With increasing $h$, the region of $\sta{P}_0$ widens and overlaps with the region of C: the states C and $\sta{P}_0$ coexist (C+$\sta{P}_0$) [Figs.~\ref{fig:phase}(c)--\ref{fig:phase}(f)], and the states C and $\sta{P}_1$ coexist (C+$\sta{P}_1$) at $h=0.7$ [Fig.~\ref{fig:phase}(f)].

\section{Numerical simulations}
\label{sec:numerics}
MC simulations follow the update rule of Sec.~\ref{sec:update} with $N=1.5\times10^5$. For each $h$, both the MC simulations and the MFT start from one of two initial conditions,
\begin{alignat}{2}
&\text{up:}&\quad m_+&=m_0=m_-=1,
\label{eq:ic_up}\\
&\text{polarized:}&\quad m_+&=-m_-=1,\quad m_0=0.
\label{eq:ic_pol}
\end{alignat}
Where two states coexist, the up initial condition leads to C or A, and the polarized initial condition leads to $\sta{P}_0$ or $\sta{P}_1$. Because the runs at different $h$ are independent, a discontinuous transition appears as a jump in the steady state reached from the given initial condition. Details of the MC simulations are provided in the SM.

\begin{figure*}[t]
\includegraphics[width=\textwidth]{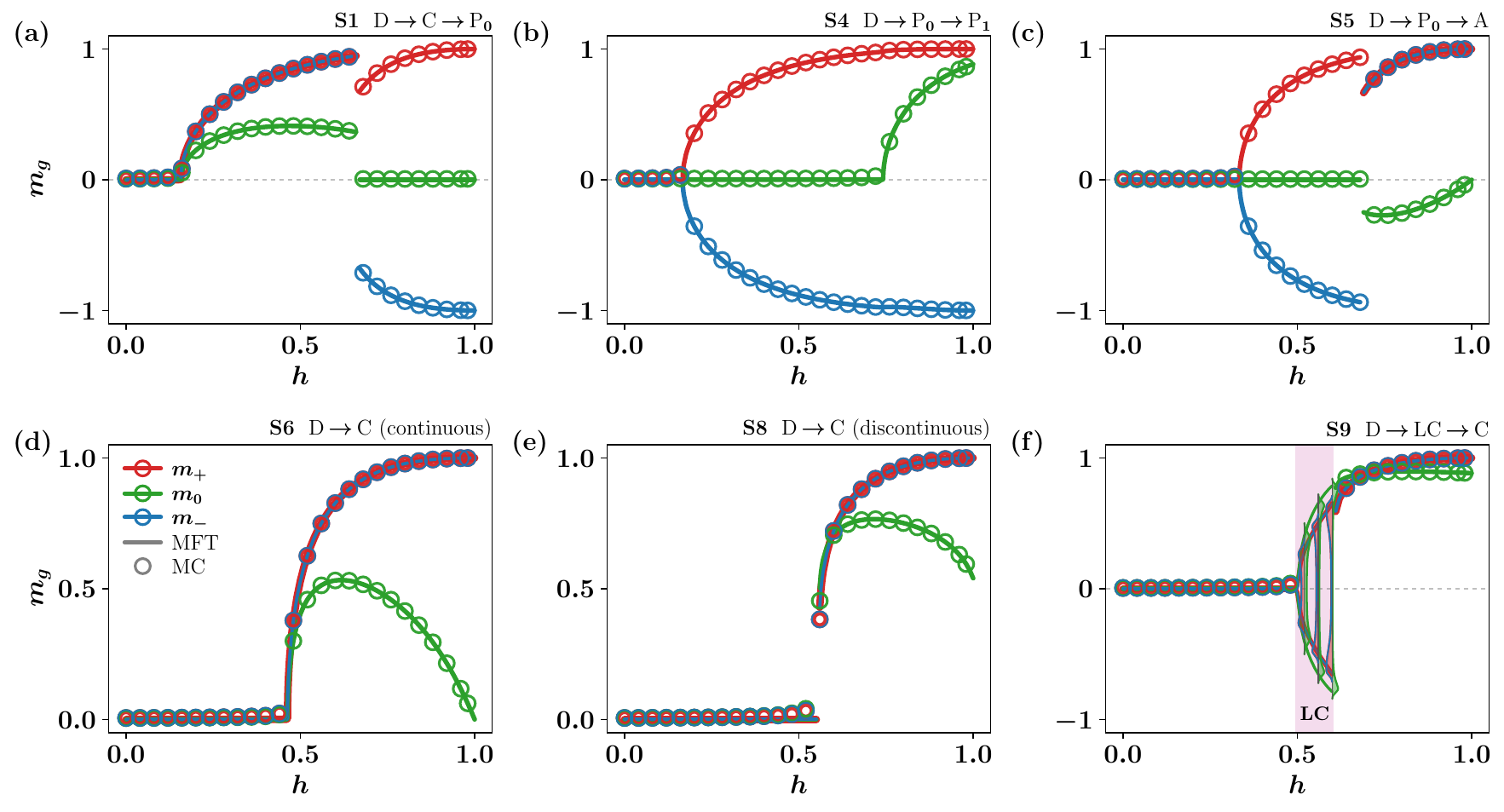}
\caption{Faction opinions $m_+$ (red), $m_0$ (green), and $m_-$ (blue) versus $h$ for six sets that represent the distinct sequences of states: (a) S1, (b) S4, (c) S5, (d) S6, (e) S8, and (f) S9 of Table~\ref{tab:sets}. The initial condition is polarized in (a) and (b) and up in (c)\babelhyphen{--}(f). Lines and circles show the MFT and the MC results for $N=1.5\times10^5$, respectively; the lines are broken only at discontinuous transitions. The pole opinions are shown with $m_+\ge0\ge m_-$ in the polarized states and as $|m_\pm|$ in the other states; the center opinion $m_0$ is shown with the sign relative to the pole opinions: positive in C and $\sta{P}_1$ and negative in A. Shading in (f) marks the LC window of the MFT, $h_H<h<h_{\mathit{SN}}$, where the lines show the envelope $\pm\max_t|m_g(t)|$ of the limit cycle and the violins show the distributions of $m_\pm(t)$ (left) and $m_0(t)$ (right) in the MC simulations.}
\label{fig:order}
\end{figure*}

Figure~\ref{fig:order} shows the faction opinions for six representative sets, from the polarized initial condition in Figs.~\ref{fig:order}(a) and \ref{fig:order}(b) and from the up initial condition in Figs.~\ref{fig:order}(c)\babelhyphen{--}\ref{fig:order}(f). The SM shows the faction opinions of all nine sets for both initial conditions.

Figures~\ref{fig:order}(a)\babelhyphen{--}\ref{fig:order}(c) show the sequences of states of S1, S4, and S5, which contain polarized states,
\begin{align}
\begin{aligned}
&\text{S1:}&\quad&\sta{D}\to\sta{C}\to\sta{P}_0,\\
&\text{S4:}&\quad&\sta{D}\to\sta{P}_0\to\sta{P}_1,\\
&\text{S5:}&\quad&\sta{D}\to\sta{P}_0\to\sta{A}.
\end{aligned}
\label{eq:seq_pol}
\end{align}
The first transition is continuous and occurs at $h_c$ in S1 and at $h_P$ in S4 and S5. The second transition is discontinuous in S1 and S5 and continuous in S4.

Figures~\ref{fig:order}(d)\babelhyphen{--}\ref{fig:order}(f) show the sequences of states of S6, S8, and S9, which contain no polarized state,
\begin{align}
\begin{aligned}
&\text{S6:}&\quad&\sta{D}\to\sta{C},\\
&\text{S8:}&\quad&\sta{D}\to\sta{C},\\
&\text{S9:}&\quad&\sta{D}\to\sta{LC}\to\sta{C}.
\end{aligned}
\label{eq:seq_cons}
\end{align}
The first transition is continuous in S6, discontinuous in S8, and oscillatory in S9 and occurs at $h_c$, $\hsp$, and $h_H$, respectively. The second transition of S9 occurs at the saddle\hyph{}node point $h_{\mathit{SN}}$. In S8, the first transition occurs at the spinodal point $\hsp$, not at $h_c$, because the up initial condition leads to C wherever the consensus minima exist. In the LC state of S9, the distributions of $m_g(t)$ in the MC simulations extend over the whole range of the limit cycle of the MFT.

As $h\to1$, the factions decouple, and the center orders alone only above the critical coupling,
\begin{align}
|m_0|
\begin{cases}
=0, & 2s-1<\kc\ \ \text{(S1, S5, and S6)},\\
>0, & 2s-1>\kc\ \ \text{(S4, S8, and S9)}.
\end{cases}
\label{eq:center_h1}
\end{align}

For all nine sets and both initial conditions, the MC simulations support the MFT: the MC simulations and the MFT agree on the transition points, the transition types, and the steady\hyph{}state values.

\section{Fluctuations}
\label{sec:fluct}
\subsection{Gaussian approximation}
\label{sec:gaussian}

We describe the fluctuations around a stable fixed point by the linear\hyph{}noise approximation~\cite{vankampen2007stochastic,gardiner2009stochastic}, hereafter the Gaussian approximation. An update replaces the pre\hyph{}update opinion $\sigma$ of a voter in faction $g$ by the post\hyph{}update opinion $\sigma'$, which is independent of $\sigma$ and has mean $F(x_g)$. With $n=N/3$ voters per faction, the faction opinion $m_g$ therefore has, per sweep,
\begin{alignat}{2}
&\text{drift:}&\quad&F(x_g)-m_g,
\label{eq:drift}\\
&\text{noise variance:}&\quad&\frac{\langle(\sigma'-\sigma)^2\rangle}{n}=\frac{2\bigl[1-m_gF(x_g)\bigr]}{n}.
\label{eq:noisevar}
\end{alignat}

At the fixed points of the $(u,w)$ sector (D, C, and A) and of the $v$ sector (D and $\sta{P}_0$), the two sectors decouple, and Eqs.~\eqref{eq:drift} and \eqref{eq:noisevar} determine the fluctuations of each sector in two steps.

(i) Drift: by Eq.~\eqref{eq:drift}, the drifts of $(u,w)$ and of $v$ are the right\hyph{}hand sides of Eqs.~\eqref{eq:uwsector} and \eqref{eq:vsector}, respectively. To linear order in the deviations from a fixed point, the drifts are determined by the drift matrix $\Amat$ and the drift coefficient $\Amat_v$,
\begin{align}
\begin{aligned}
\Amat&=
\begin{pmatrix}
1-F'(x_u)\kuu & -F'(x_u)\kuw\\[2pt]
-F'(x_w)\kwu & 1-F'(x_w)\kww
\end{pmatrix},\\
\Amat_v&=1-F'(x_v)\kv,
\end{aligned}
\label{eq:Amat_main}
\end{align}
with the mean perceived opinions
\begin{align}
\begin{aligned}
x_u&=\kuu u+\kuw w,\qquad x_w=\kwu u+\kww w,\\
x_v&=\kv v.
\end{aligned}
\label{eq:x_main}
\end{align}

(ii) Noise: by Eq.~\eqref{eq:noisevar}, the noises of $(u,w)$ and of $v$ per sweep are determined by the noise matrix $V^*$ and the noise coefficient $V_v^*$,
\begin{align}
\begin{aligned}
V^*&=\mathrm{diag}\bigl[1-uF(x_u),\;2-2wF(x_w)\bigr],\\
V_v^*&=1-vF(x_v).
\end{aligned}
\label{eq:Vstar_main}
\end{align}
Summed over the many independent updates of a sweep, the noises are Gaussian and enter as the increments of Wiener processes.

\begin{figure*}[t]
\includegraphics[width=\textwidth]{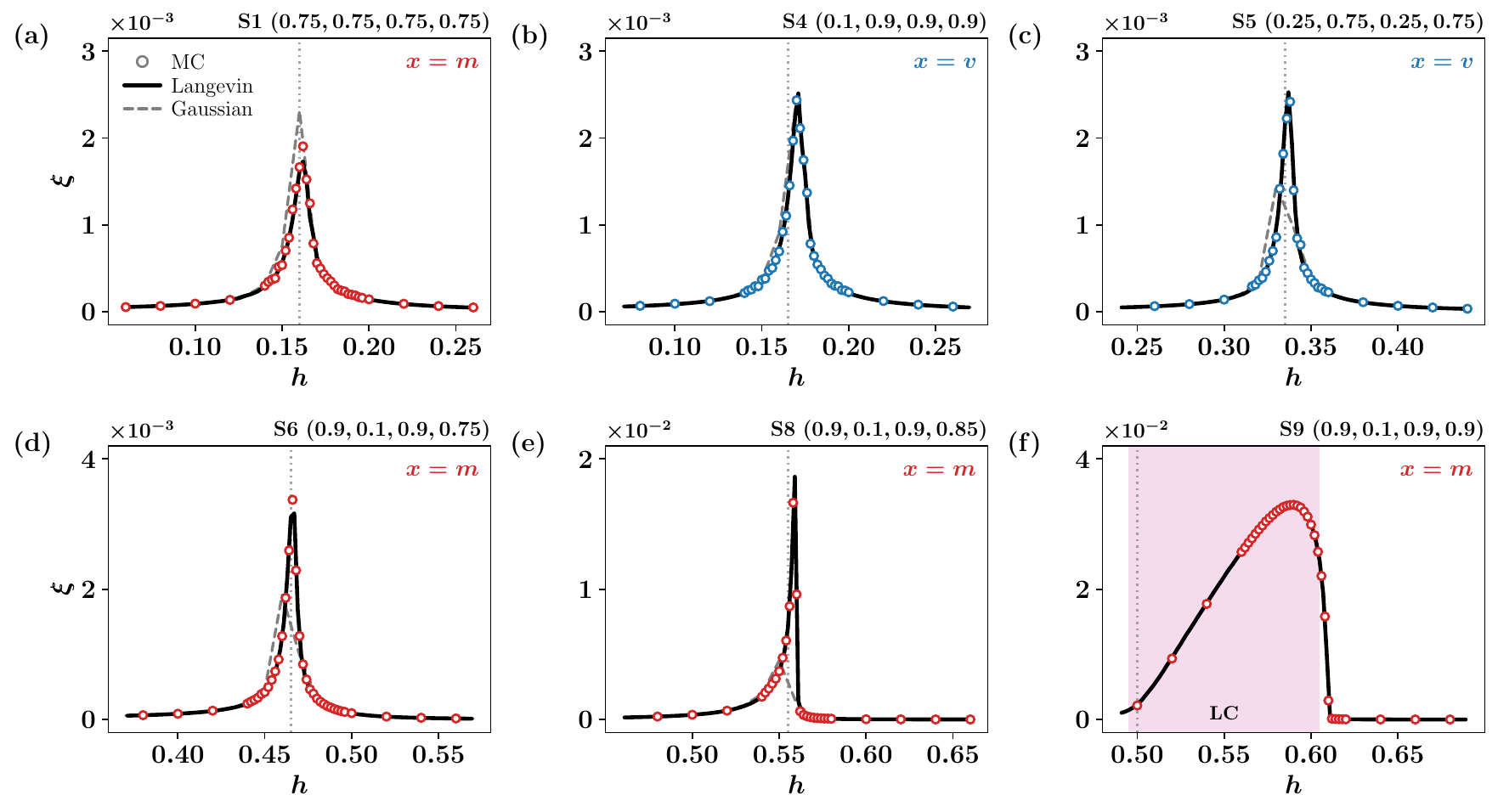}
\caption{Fluctuation $\xi$ near the transitions of the six sets of Fig.~\ref{fig:order}: (a) S1, (b) S4, (c) S5, (d) S6, (e) S8, and (f) S9, with $x=m$ (red) in (a) and (d)\babelhyphen{--}(f) (up initial condition) and $x=v$ (blue) in (b) and (c) (polarized initial condition). Symbols, black solid lines, and gray dashed lines show the MC results for $N=1.5\times10^5$, the Langevin equation, Eq.~\eqref{eq:cle}, at the same $N$, and the Gaussian approximation, Eq.~\eqref{eq:xi_gauss}, respectively. Blocking error bars of the MC results are smaller than the symbols. Vertical dotted lines mark the mean\hyph{}field transition points [the Hopf point in (f)]. The vertical scales differ among the panels. Shading in (f) marks the LC window.}
\label{fig:fluct}
\end{figure*}

Steps (i) and (ii) give the equations for the deviations $\phi=(\delta u,\delta w)^{\top}$ and $\delta v$,
\begin{align}
\begin{aligned}
d\phi&=-\Amat\,\phi\,dt+\sqrt{\frac{3V^*}{N}}\,d\mathcal{W},\\
d(\delta v)&=-\Amat_v\,\delta v\,dt+\sqrt{\frac{3V_v^*}{N}}\,d\mathcal{W}_v,
\end{aligned}
\label{eq:OU_main}
\end{align}
where $\mathcal{W}$ and $\mathcal{W}_v$ are a two\hyph{}component and a one\hyph{}component Wiener process, respectively, and $\Amat$, $\Amat_v$, $V^*$, and $V_v^*$ are evaluated at the fixed point. In the steady state, the covariance $V\equiv\langle\phi\phi^{\top}\rangle$ and the variance $\mathrm{Var}(v)$ satisfy the Lyapunov equations
\begin{align}
\Amat V+V\Amat^{\top}=\frac{3}{N}V^*,\qquad2\Amat_v\mathrm{Var}(v)=\frac{3}{N}V_v^*.
\label{eq:lyapunov_main}
\end{align}
Solving Eq.~\eqref{eq:lyapunov_main} gives the variances of the global opinion and of the polarization,
\begin{align}
\mathrm{Var}(m)\simeq\frac{a_V}{N\det\Amat},\qquad\mathrm{Var}(v)=\frac{3V_v^*}{2N\Amat_v},
\label{eq:var_main}
\end{align}
with an amplitude $a_V$ that remains finite as $\det\Amat\to0$ (see the SM).

The variances of Eq.~\eqref{eq:var_main} diverge where $\det\Amat$ and $\Amat_v$ vanish. Equation~\eqref{eq:G} determines how $\det\Amat$ vanishes: differentiating $G(u)$ along the center nullcline gives
\begin{align}
\det\Amat=\bigl[1-F'(x_w)\kww\bigr]\frac{dG}{du},
\label{eq:detA_identity}
\end{align}
where the prefactor is positive for $\kww<\kc$. At the fixed points of D and C near $h_c$, $dG/du$ is proportional to $\ell_1\propto h_c-h$; at the spinodal point, $dG/du$ vanishes as a square root; at the fixed points of D and $\sta{P}_0$ near $h_P$, $\Amat_v$ is proportional to $\kv-\kc\propto h-h_P$ (see the SM). Therefore, $\det\Amat$ and $\Amat_v$ vanish as
\begin{align}
\begin{alignedat}{2}
\det\Amat&\propto|h-h_c|&\quad&\text{at }h_c,\\
\det\Amat&\propto(h-\hsp)^{1/2}&\quad&\text{at }\hsp,\\
\Amat_v&\propto|h-h_P|&\quad&\text{at }h_P.
\end{alignedat}
\label{eq:detA_main}
\end{align}

With Eq.~\eqref{eq:var_main}, Eq.~\eqref{eq:detA_main} gives the fluctuation exponent $\gamma$, the exponent with which the variances diverge as $h$ approaches a transition point within a state,
\begin{align}
\begin{alignedat}{3}
&\text{continuous, TP:}&\quad&\text{D and C at }h_c,&\quad&\gamma=1,\\
&\text{discontinuous:}&\quad&\text{D at }h_c,&\quad&\gamma=1,\\
&\text{discontinuous:}&\quad&\text{C at }\hsp,&\quad&\gamma=1/2,\\
&\text{polarization:}&\quad&\text{D and }\sta{P}_0\text{ at }h_P,&\quad&\gamma=1.
\end{alignedat}
\label{eq:gamma}
\end{align}
Numerical solutions of the Lyapunov equation confirm Eq.~\eqref{eq:gamma} (see the SM).

\subsection{Langevin equation}
\label{sec:langevin}

By Eq.~\eqref{eq:gamma}, the variances of the Gaussian approximation diverge at the transition points, whereas the nonlinear terms of Eqs.~\eqref{eq:drift} and \eqref{eq:noisevar} bound the fluctuations at finite $N$. We therefore keep both equations without linearization, which gives the Langevin equation~\cite{vankampen2007stochastic,gillespie2000cle}
\begin{align}
dm_g=\bigl[F(x_g)-m_g\bigr]dt+\sqrt{\frac{2\bigl[1-m_gF(x_g)\bigr]}{n}}\,d\mathcal{W}_g,
\label{eq:cle}
\end{align}
with independent Wiener processes $\mathcal{W}_g$. We integrate Eq.~\eqref{eq:cle} from the same initial conditions as the MC simulations (see the SM).

We measure the fluctuation by
\begin{align}
\begin{aligned}
\xi&=\langle x^2\rangle-\langle|x|\rangle^2,\\
x&=
\begin{cases}
m, & \text{consensus transition},\\
v, & \text{polarization transition}.
\end{cases}
\end{aligned}
\label{eq:xi}
\end{align}
In the Gaussian approximation, $\xi$ follows from the variance $\mathrm{Var}(x)$ at the mean\hyph{}field fixed point (see the SM),
\begin{align}
\xi=
\begin{cases}
\mathrm{Var}(x), & \text{ordered state},\\
(1-2/\pi)\,\mathrm{Var}(x), & \text{D}.
\end{cases}
\label{eq:xi_gauss}
\end{align}

Figure~\ref{fig:fluct} compares the MC simulations, the Langevin equation, and the Gaussian approximation for the six sets of Fig.~\ref{fig:order}. The Langevin equation and the Gaussian approximation agree with the MC simulations across every transition and only away from the transition points, respectively. In the LC state [Fig.~\ref{fig:fluct}(f)], $\xi$ measures the deterministic oscillation of $m$. The SM shows all nine sets and the dependence of the peak height on $N$ at the continuous transitions and at the TP.

\section{Summary and discussion}
\label{sec:summary}
The polar voter model extends two\hyph{}camp majority\hyph{}rule dynamics by a center faction; the fidelity of perception depends on the factions of the voter and of the neighbor. The coupling between the center and the poles shifts the consensus threshold but not the polarization threshold. Relative to the consensus threshold without the coupling, reciprocal coupling and nonreciprocal coupling lower and raise the consensus threshold, respectively. The center thus acts as a bridge between the poles under reciprocal coupling, promoting consensus over polarization, and as a frustrating agent under nonreciprocal coupling.

The coupling also determines the type of the consensus transition. Without the coupling and under reciprocal coupling, the consensus transition is continuous. Under nonreciprocal coupling, the consensus transition changes from continuous to discontinuous and then becomes oscillatory as the fidelity $s$ among center voters increases. The order\hyph{}parameter exponent $\beta$ and the fluctuation exponent $\gamma$ depend on the type of the consensus transition,
\begin{align}
\begin{alignedat}{2}
&\text{continuous:}&\quad&\beta=1/2,\quad\gamma=1,\\
&\text{TP:}&\quad&\beta=1/4,\quad\gamma=1,\\
&\text{discontinuous:}&\quad&\gamma=1/2\ \text{at }\hsp,\quad\gamma=1\ \text{at }h_c.
\end{alignedat}
\label{eq:sum_exponents}
\end{align}
At the oscillatory transition, the oscillation amplitude $u_{\max}$ grows from the Hopf point $h_H$, and the period $T$ of the limit cycle diverges at the saddle\hyph{}node point $h_{\mathit{SN}}$,
\begin{align}
u_{\max}\propto(h-h_H)^{1/2},\qquad T\propto(h_{\mathit{SN}}-h)^{-1/2}.
\label{eq:sum_osc}
\end{align}
At the polarization transition, which is continuous, the fluctuation exponent is $\gamma=1$. At finite $N$, the Langevin equation reproduces the fluctuations of the MC simulations at every transition.

At strong homophily, the center stabilizes two new states, the anti\hyph{}aligned state A and the asymmetric polarized state $\sta{P}_1$, and the consensus state C coexists with the polarized states $\sta{P}_0$ and $\sta{P}_1$.

Nonreciprocal coupling links the polar voter model to nonreciprocal phase transitions in active and driven matter~\cite{fruchart2021nonreciprocal} and to the effects of contrarians in opinion models and oscillator models~\cite{galam2004contrarian,hong2011conformist}. Continuous and discontinuous transition lines also meet in three\hyph{}state equilibrium models~\cite{lawrie1984tricritical,blume1966ising,capel1966anisotropy,kim2024entropy}, and changes in transition type occur in nonlinear voter models~\cite{castellano2009nonlinear,nyczka2012qvoter}, inertial majority\hyph{}vote models~\cite{chen2017inertia}, and the shy voter model~\cite{kim2026shy}. A third faction provides another mechanism for changing the transition type, and nonreciprocal coupling adds an oscillatory regime absent from equilibrium models.

The polar voter model combines a structure (three factions with homophily) and a dynamics (the majority rule under misperception). The present study considers the simplest setting: three factions of equal size, with annealed neighborhoods of fixed degree in the mean\hyph{}field limit. The polar voter model can be generalized in structure and in dynamics. In structure, hubs (voters with many neighbors)~\cite{dorogovtsev2008critical,sood2005heterogeneous,sood2008heterogeneous,jang2015ashkin,kim2025ashkin,kim2026heterogeneous} and factions of unequal size add heterogeneity among the voters and among the factions, respectively. In dynamics, the coupling between the layers of a multiplex network~\cite{min2019multilayer,kim2021link} and hidden opinions~\cite{gastner2018concealed,kim2024entropy,kim2026shy} add a new interaction and a new source of disorder, respectively. The generalizations in structure and in dynamics remain for future work.

Surveys of how partisans perceive opponents and independents~\cite{iyengar2019affective,ahler2018parties} can locate real societies in the fidelity space $(p,q,r,s)$. In summary, whether a society reaches consensus, polarizes, or oscillates depends not only on how the two camps perceive each other but also on how the two camps and the third faction perceive one another.

\section*{Data availability}
The code that supports the mean\hyph{}field and Langevin results of this article and the Monte Carlo data are available upon reasonable request from the authors.

\begin{acknowledgments}
This work was supported by the National Research Foundation of Korea (Grant No. RS-2023-00279802 and No. RS-2026-25556154).
\end{acknowledgments}

\putbib[Polar_Voter_References]
\end{bibunit}

\clearpage
\newpage

\onecolumngrid
\raggedbottom

\begin{bibunit}[apsrev4-2]
\SetBibliographyUnit{.sm}{S}

\setcounter{section}{0}
\setcounter{equation}{0}
\setcounter{figure}{0}
\setcounter{table}{0}
\renewcommand{\thesection}{S\arabic{section}}
\renewcommand{\theHsection}{S\arabic{section}}
\renewcommand{\theequation}{S\arabic{equation}}
\renewcommand{\thefigure}{S\arabic{figure}}
\renewcommand{\theHfigure}{S\arabic{figure}}
\renewcommand{\thetable}{S\arabic{table}}
\renewcommand{\theHtable}{S\arabic{table}}

\begin{center}
{\large\bfseries Supplemental Material}\\[4pt]
{\itshape A Polar Voter Model: A Third Faction Reshapes Collective Opinion}\\[2pt]
Cook Hyun Kim and B. Kahng
\end{center}

\vspace{6pt}

\section{Mean-field equations and expansion coefficients}
\label{sm:mft}
This section supplements the mean\hyph{}field solution of Sec.~\ref{sec:mft} of the main text.

\subsection{Majority rule}

The majority rule turns the sum in Eq.~\eqref{eq:Psi} of the main text into a cubic polynomial of $\rho_g$. Because the voter adopts opinion $+1$ with probability $1$ for $j\ge3$ perceived $+1$ opinions and with probability $1/2$ for $j=2$,
\begin{align}
\Psi_g=\rho_g^4+4\rho_g^3(1-\rho_g)+\tfrac12\cdot6\rho_g^2(1-\rho_g)^2=3\rho_g^2-2\rho_g^3.
\label{eq:sm_major}
\end{align}

\subsection{Sectors and linear stability}

The mean\hyph{}field equations, Eq.~\eqref{eq:mft} of the main text, preserve each sector: a trajectory that starts in the $(u,w)$ sector ($v=0$) or in the $v$ sector ($u=w=0$) stays in the same sector, so the two sectors do not mix. In the two sectors, the mean perceived opinions are
\begin{align}
v\text{ sector:}\quad x_\pm=\pm(a-bP)v,\quad x_0=0,\qquad(u,w)\text{ sector:}\quad x_\pm=(a+bP)u+bQw,\quad x_0=2bRu+aSw,
\label{eq:sm_x_v}
\end{align}
which give the equations of motion in the two sectors, Eqs.~\eqref{eq:vsector} and \eqref{eq:uwsector} of the main text, respectively.

The state D belongs to both sectors, and the linearized dynamics around D separates into the two sectors: a small deviation $\delta v$ and a small deviation $\phi=(\delta u,\delta w)^{\top}$ evolve independently,
\begin{align}
v\text{ sector:}\quad\delta\dot v=\lambda_v\,\delta v,\qquad(u,w)\text{ sector:}\quad\dot\phi=-\Amat\phi,
\label{eq:sm_lin_v}
\end{align}
where $\lambda_v$ is the growth rate of Eq.~\eqref{eq:lambda_v} of the main text and, with $F'(0)=1/\kc$,
\begin{align}
\Amat=I-\frac{1}{\kc}\begin{pmatrix}\kuu&\kuw\\ \kwu&\kww\end{pmatrix}
\label{eq:sm_A_D}
\end{align}
is the drift matrix $\Amat$ of Eq.~\eqref{eq:Amat_main} of the main text at D. The eigenvalues of $-\Amat$ are the growth rates $\lambda_\pm$ of Eq.~\eqref{eq:lambda}. The state D loses stability where the real part of a growth rate changes from negative to positive, which gives Eqs.~\eqref{eq:pol_line}\babelhyphen{--}\eqref{eq:hopf_line} of the main text in terms of $\lambda_v$ and $\Amat$,
\begin{align}
\text{polarization line:}\quad\lambda_v=0,\qquad\text{consensus line:}\quad\det\Amat=0,\qquad\text{Hopf line:}\quad\mathrm{tr}\,\Amat=0.
\label{eq:sm_pol_line}
\end{align}
On the Hopf line, the deviation $\phi$ oscillates with the angular frequency $\omega$: $\lambda_\pm=\pm i\omega$ with $\omega^2=\det\Amat=-\Delta/(4\kc^2)$.

\subsection{No coupling}

Without the coupling ($q=r=1/2$), all transitions out of D are continuous, and no limit cycle exists. Because $\kuw=\kwu=0$, Eq.~\eqref{eq:uwsector} of the main text decouples into
\begin{align}
\dot u=-u+F(\kuu u),\qquad\dot w=-w+F(\kww w).
\label{eq:sm_inert}
\end{align}
Like Eq.~\eqref{eq:vsector}, each of the two equations is one\hyph{}dimensional with a negative cubic term.

\subsection{Expansion coefficients}

This subsection derives the coefficient $\ell_5$ of Eq.~\eqref{eq:G} of the main text and shows that $\ell_5>0$ at the TP. The derivation assumes $0\le\kww<\kc$. Extending the center nullcline, Eq.~\eqref{eq:w_main} of the main text, to fifth order, $w=\zeta u+w_3u^3+w_5u^5+O(u^7)$, and using $\kwu+\kww\zeta=\kc\zeta$ gives
\begin{align}
w_5=-\frac{3\kc^3\zeta^2\kww}{2(\kc-\kww)}\,w_3.
\label{eq:sm_w}
\end{align}
Substituting $w(u)$ into $G(u)$ gives $\ell_1$ and $\ell_3$ of Eqs.~\eqref{eq:ell1} and \eqref{eq:ell3} of the main text and
\begin{align}
\ell_5=\frac{3(\kuu+\kuw\zeta)^2\kuw w_3}{2}-\frac{\kuw w_5}{\kc}.
\label{eq:sm_ell}
\end{align}
On the consensus line, $\kuu+\kuw\zeta=\kc$, and
\begin{align}
\ell_5=-\frac{3\kc^6}{4}\,\frac{\kuw\zeta^3}{\kc-\kww}\left[1+\frac{\zeta^2\kww}{\kc-\kww}\right].
\label{eq:sm_ell_line}
\end{align}
At the TP, $\ell_3=0$ gives $\kuw\zeta^3=-(\kc-\kww)$, which is Eq.~\eqref{eq:tp} of the main text, and
\begin{align}
\ell_5=\frac{3\kc^6}{4}\left[1+\frac{\zeta^2\kww}{\kc-\kww}\right],
\label{eq:sm_ell5_tp}
\end{align}
which is positive.

\subsection{Numerical solutions of the mean\hyph{}field equations}

The mean\hyph{}field results of Figs.~\ref{fig:phase} and \ref{fig:order} of the main text and of Figs.~\ref{fig:sm_up} and \ref{fig:sm_polar} are numerical solutions of the mean\hyph{}field equations, Eq.~\eqref{eq:mft} of the main text. We integrate the mean\hyph{}field equations by the fourth\hyph{}order Runge\babelhyphen{--}Kutta method with $\Delta t=0.1$.

The integration starts from four initial conditions,
\begin{alignat}{2}
&\text{up:}&\quad&m_+=m_0=m_-=1,
\label{eq:sm_ic_up}\\
&\text{polarized:}&\quad&m_+=-m_-=1,\quad m_0=0,
\label{eq:sm_ic_pol}\\
&\text{anti\hyph{}aligned:}&\quad&m_+=m_-=1,\quad m_0=-1,
\label{eq:sm_ic_anti}\\
&\text{random:}&\quad&m_+=m_0=m_-=0,
\label{eq:sm_ic_rand}
\end{alignat}
where Eqs.~\eqref{eq:sm_ic_up} and \eqref{eq:sm_ic_pol} are Eqs.~\eqref{eq:ic_up} and \eqref{eq:ic_pol} of the main text and the random initial condition corresponds to unbiased random opinions in every faction. In all four initial conditions, $0.99$ replaces $1$, and a small fixed perturbation, $(10^{-3},2\times10^{-3},-1.5\times10^{-3})$, moves the initial state out of the two sectors.

The two mean\hyph{}field calculations of the paper differ in the grid and in the initial conditions,
\begin{alignat}{3}
&\text{Fig.~\ref{fig:order} (main text), Figs.~\ref{fig:sm_up} and \ref{fig:sm_polar}:}&\quad&10^4+1\text{ values of }h\text{ in }[0,1],&\quad&\text{up and polarized},
\label{eq:sm_calc_h}\\
&\text{Fig.~\ref{fig:phase} (main text):}&\quad&101\times101\text{ points in the }(p,q)\text{ plane},&\quad&\text{all four initial conditions}.
\label{eq:sm_calc_pq}
\end{alignat}

Each run, one integration from one initial condition at one grid point, ends in a fixed point or in the LC state. Every $10^4$ steps, we test the last $10^3$ steps. A run has converged to a fixed point if $|\dot m_g|<10^{-6}$ at the mean of the last $10^3$ steps and if the variance of $m_g$ over the last $10^3$ steps is below $10^{-10}$. A run that has not converged after $2.5\times10^5$ steps and has a variance above $10^{-8}$ is classified as the LC state. For Fig.~\ref{fig:phase} of the main text, each converged run is assigned to a state of Sec.~\ref{sec:states} of the main text from $(u,v,w)$, where a magnitude below $10^{-2}$ counts as zero, and each grid point shows the set of states reached from the four initial conditions.

The consensus branch of the mean\hyph{}field equations confirms the order\hyph{}parameter exponents of the main text. We follow the consensus branch by Newton iteration for $10^{-6}<h-h_c<5\times10^{-2}$ and fit $|m|\propto(h-h_c)^{\beta}$. The fits agree with $\beta=1/2$ for S1 and S6 and with $\beta=1/4$ for S7.

\clearpage
\newpage
\section{Opinion cycles of S9}
\label{sm:lc}
This section checks Eqs.~\eqref{eq:lc_amp} and \eqref{eq:lc_period} of the main text against numerical solutions of the mean\hyph{}field equations for S9. The drift matrix $\Amat$ of Eq.~\eqref{eq:Amat_main} of the main text determines the onset and the end of the limit cycle.

\begin{figure}[h]
\centering
\includegraphics[width=0.6666666667\textwidth]{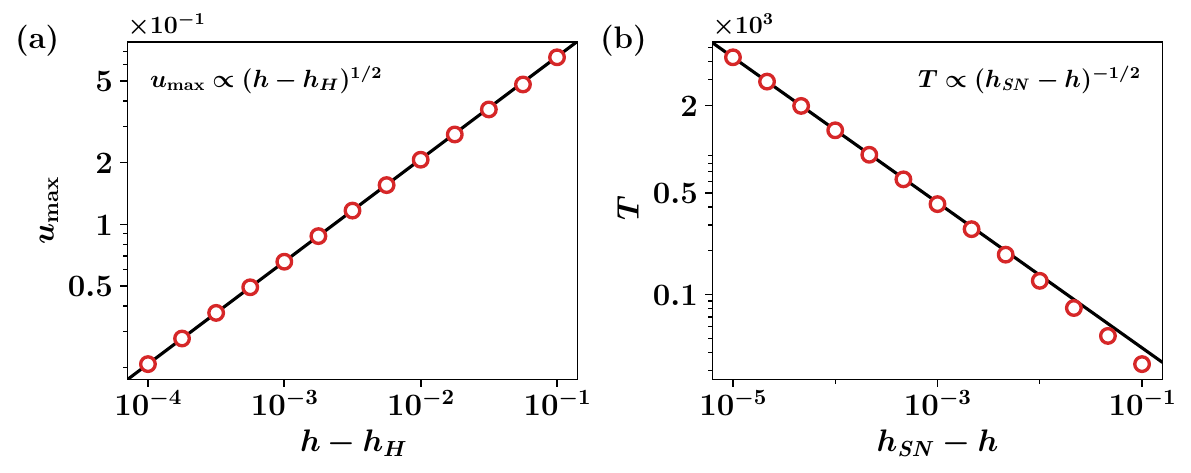}
\caption{Limit cycle of S9 from numerical solutions of the mean\hyph{}field equations (circles), on logarithmic scales. (a) Oscillation amplitude $u_{\max}$ versus $h-h_H$. (b) Period $T$ versus $h_{\mathit{SN}}-h$. The lines have the slopes $1/2$ in (a) and $-1/2$ in (b). Each point follows from the integration of Eq.~\eqref{eq:mft} of the main text over ten periods after a transient.}
\label{fig:sm_lc}
\end{figure}

(i) Onset: the limit cycle sets in at the Hopf point $h_H$, where $\mathrm{tr}\,\Amat=0$ at D. For S9, Eq.~\eqref{eq:hopf_line} of the main text gives $h_H=1/2$, and $\det\Amat=1/25$ at D gives the angular frequency $\omega=1/5$. Figure~\ref{fig:sm_lc}(a) shows the oscillation amplitude $u_{\max}$ versus $h-h_H$.

(ii) End: the limit cycle ends at the saddle\hyph{}node point $h_{\mathit{SN}}$, where $\det\Amat=0$ at the consensus fixed point. For S9, the fixed\hyph{}point condition of Eq.~\eqref{eq:uwsector} of the main text and $\det\Amat=0$ give $h_{\mathit{SN}}$ numerically. Figure~\ref{fig:sm_lc}(b) shows the period $T$ versus $h_{\mathit{SN}}-h$.

Near $h_H$ and $h_{\mathit{SN}}$, $u_{\max}$ and $T$ follow straight lines of slopes $1/2$ and $-1/2$ on logarithmic scales, in agreement with Eqs.~\eqref{eq:lc_amp} and \eqref{eq:lc_period} of the main text, respectively.

\clearpage
\newpage
\section{Faction opinions of all nine sets}
\label{sm:polar}
\begin{figure}[h]
\includegraphics[width=1.0\textwidth]{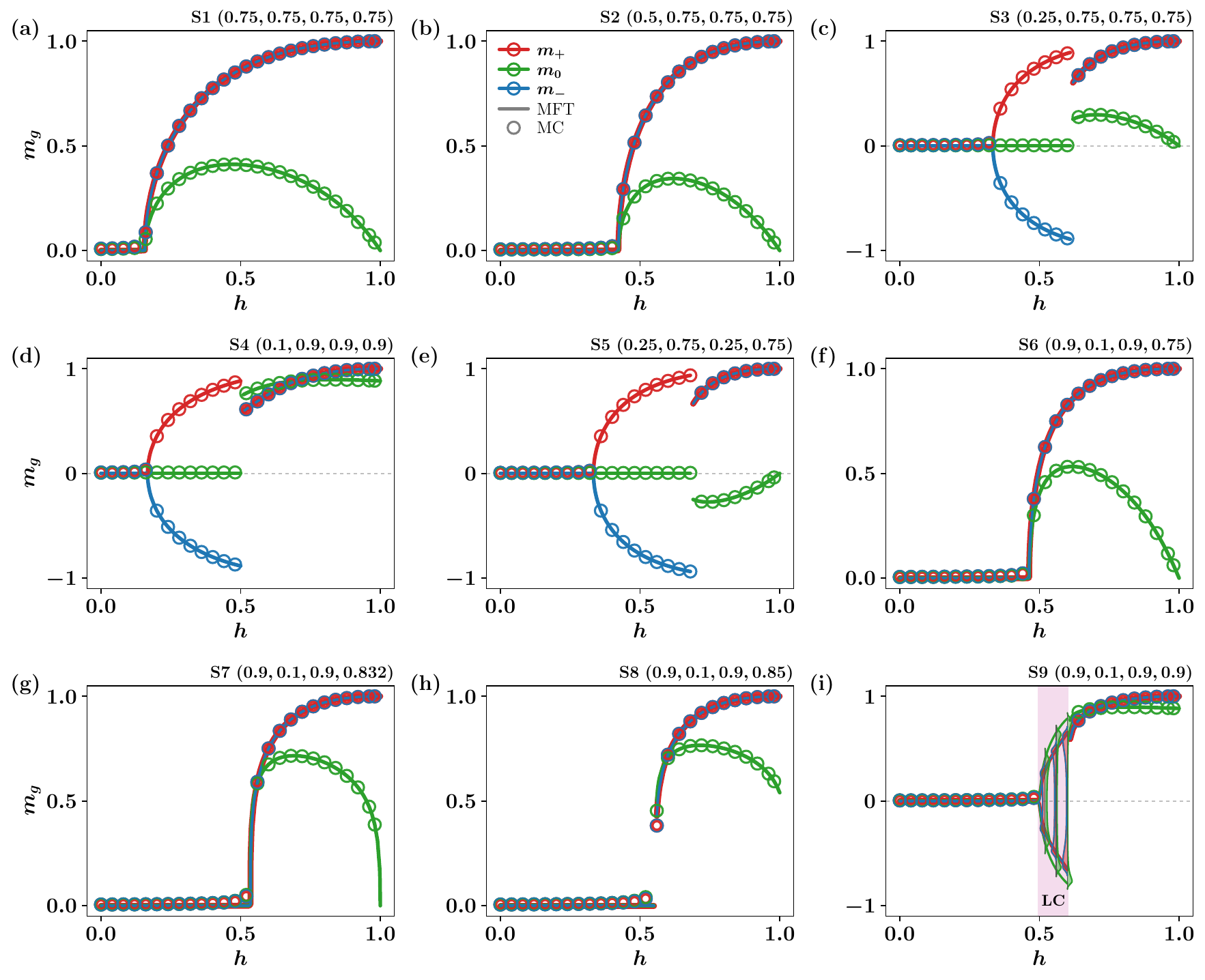}
\caption{Faction opinions $m_+$ (red), $m_0$ (green), and $m_-$ (blue) versus $h$ for (a) S1 to (i) S9 from the up initial condition, with the conventions of Fig.~\ref{fig:order} of the main text.}
\label{fig:sm_up}
\end{figure}

\begin{figure}[h]
\includegraphics[width=1.0\textwidth]{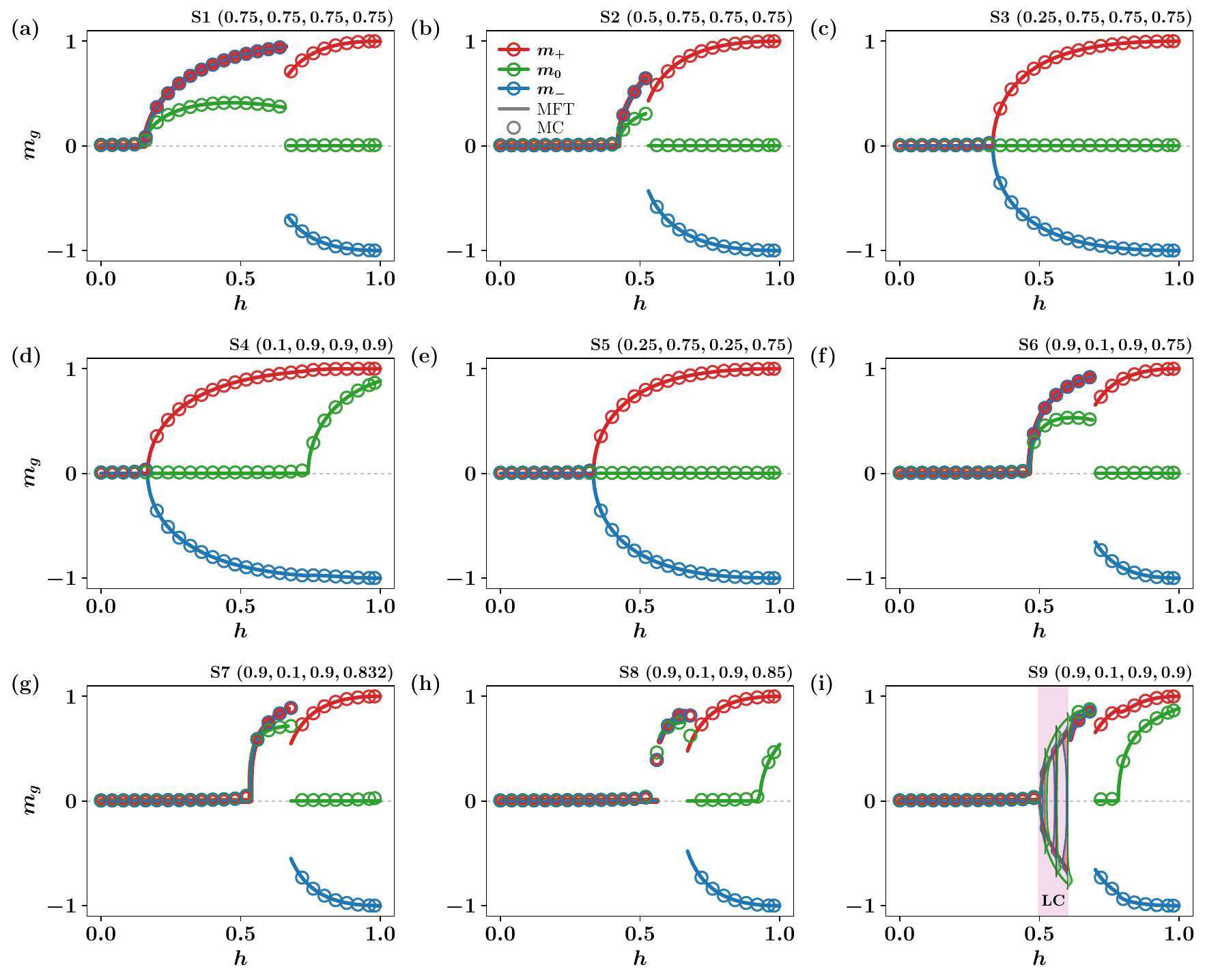}
\caption{Faction opinions versus $h$ for (a) S1 to (i) S9, as in Fig.~\ref{fig:sm_up}, but from the polarized initial condition.}
\label{fig:sm_polar}
\end{figure}

This section shows the faction opinions of all nine sets from the up initial condition (Fig.~\ref{fig:sm_up}) and from the polarized initial condition (Fig.~\ref{fig:sm_polar}). Figure~\ref{fig:order} of the main text shows six of the eighteen panels.

From the up initial condition (Fig.~\ref{fig:sm_up}), the sequences of states are
\begin{align}
\begin{aligned}
&\text{S1, S2, S6, S7, and S8:}&\quad&\sta{D}\to\sta{C},\\
&\text{S9:}&\quad&\sta{D}\to\sta{LC}\to\sta{C},\\
&\text{S3 and S4:}&\quad&\sta{D}\to\sta{P}_0\to\sta{C},\\
&\text{S5:}&\quad&\sta{D}\to\sta{P}_0\to\sta{A}.
\end{aligned}
\label{eq:sm_seq_up}
\end{align}
The D$\to$C transition is continuous in S1, S2, S6, and S7 and discontinuous in S8, where the transition occurs at the spinodal point $\hsp$. In S3, S4, and S5, the first and the second transitions are continuous and discontinuous, respectively, and the first transition occurs at $h_P$.

From the polarized initial condition (Fig.~\ref{fig:sm_polar}), the sequences of states are
\begin{align}
\begin{aligned}
&\text{S3 and S5:}&\quad&\sta{D}\to\sta{P}_0,\\
&\text{S4:}&\quad&\sta{D}\to\sta{P}_0\to\sta{P}_1,\\
&\text{S1, S2, S6, and S7:}&\quad&\sta{D}\to\sta{C}\to\sta{P}_0,\\
&\text{S8:}&\quad&\sta{D}\to\sta{C}\to\sta{P}_0\to\sta{P}_1,\\
&\text{S9:}&\quad&\sta{D}\to\sta{LC}\to\sta{C}\to\sta{P}_0\to\sta{P}_1.
\end{aligned}
\label{eq:sm_seq_pol}
\end{align}
Up to the first transition, the two initial conditions lead to the same states. The C$\to\sta{P}_0$ transition is discontinuous, and the $\sta{P}_0\to\sta{P}_1$ transition is continuous.

\clearpage
\newpage
\section{Gaussian approximation}
\label{sm:fluct}
For the main text, this section derives Eqs.~\eqref{eq:drift}\babelhyphen{--}\eqref{eq:gamma} and Eq.~\eqref{eq:xi_gauss} and details the Gaussian approximation of $\xi$.

\subsection{Drift and noise}

The faction opinion $m_g$ changes in each sweep by a drift and a noise, Eqs.~\eqref{eq:drift} and \eqref{eq:noisevar} of the main text. An update of a voter in faction $g$ changes $m_g$ by
\begin{align}
\Delta m_g=\frac{\sigma'-\sigma}{n},\qquad n=\frac{N}{3},
\label{eq:sm_dm}
\end{align}
and each faction receives $n$ updates per sweep on average. Per sweep, the first and the second moments of $\Delta m_g$ are
\begin{align}
\text{drift:}\quad n\langle\Delta m_g\rangle=\langle\sigma'-\sigma\rangle,\qquad\text{noise variance:}\quad n\langle(\Delta m_g)^2\rangle=\frac{\langle(\sigma'-\sigma)^2\rangle}{n},
\label{eq:sm_drift}
\end{align}
which are Eqs.~\eqref{eq:drift} and \eqref{eq:noisevar} of the main text.

Around a stable fixed point, the deviation of the three faction opinions obeys a linear equation with Gaussian noise,
\begin{align}
d\phi_3=-\Amat_3\phi_3\,dt+\sqrt{\frac{\mathcal{B}}{n}}\,d\mathcal{W}_3,
\label{eq:sm_OU3}
\end{align}
with
\begin{align}
\phi_3=(\delta m_+,\delta m_0,\delta m_-)^{\top},\qquad\Amat_3=I-\mathrm{diag}[F'(x_g)]\,K,\qquad\mathcal{B}=\mathrm{diag}\{2[1-m_gF(x_g)]\},
\label{eq:sm_OU3_def}
\end{align}
where $\mathcal{W}_3$ is a three\hyph{}component Wiener process and $\Amat_3$ and $\mathcal{B}$ are evaluated at the fixed point. The matrix $\mathcal{B}$ is diagonal because the updates of different factions are independent. In the steady state, the covariance $V_3\equiv\langle\phi_3\phi_3^{\top}\rangle$ satisfies the Lyapunov equation
\begin{align}
\Amat_3V_3+V_3\Amat_3^{\top}=\frac{\mathcal{B}}{n}.
\label{eq:sm_lyap3}
\end{align}

The variance of an observable $x$ follows from $V_3$,
\begin{align}
x=c_3\cdot(m_+,m_0,m_-)^{\top},\qquad\mathrm{Var}(x)=c_3^{\top}V_3c_3,\qquad c_3=(1,1,1)^{\top}/3\ \ (x=m),\quad(1,0,-1)^{\top}/2\ \ (x=v).
\label{eq:sm_var_obs}
\end{align}

\subsection{Reduction to the two sectors}

At a fixed point of the $(u,w)$ sector or of the $v$ sector, Eq.~\eqref{eq:sm_OU3} separates into the two sectors. The fixed points of the $(u,w)$ sector are D, C, and A, and the fixed points of the $v$ sector are D and $\sta{P}_0$,
\begin{align}
(u,w)\text{ sector:}\quad m_+=m_-=u,\quad m_0=w,\qquad v\text{ sector:}\quad m_+=-m_-=v,\quad m_0=0.
\label{eq:sm_fp_sectors}
\end{align}
At the fixed points of both sectors,
\begin{align}
F'(x_+)=F'(x_-),\qquad\mathcal{B}_{++}=\mathcal{B}_{--},
\label{eq:sm_block}
\end{align}
so $\Amat_3$ and $\mathcal{B}$ are block diagonal in the coordinates $(u,w,v)$.

At the fixed points of the $(u,w)$ sector and of the $v$ sector, the two blocks of Eq.~\eqref{eq:sm_OU3} are the equations for the deviations $\phi$ and $\delta v$, Eq.~\eqref{eq:OU_main} of the main text. The drift matrix $\Amat$ and the drift coefficient $\Amat_v$ of Eq.~\eqref{eq:Amat_main} of the main text are the blocks of $\Amat_3$. The noise matrix $V^*$ and the noise coefficient $V_v^*$ of Eq.~\eqref{eq:Vstar_main} of the main text follow from the noise variances of $(u,w)$ and of $v$ per sweep,
\begin{align}
\frac{3V^*}{N}=\mathrm{diag}\Bigl[\frac{\mathcal{B}_{++}}{2n},\,\frac{\mathcal{B}_{00}}{n}\Bigr],\qquad\frac{3V_v^*}{N}=\frac{\mathcal{B}_{++}}{2n}.
\label{eq:sm_noise_sectors}
\end{align}

\subsection{Variance}

The variance diverges where $\det\Amat$ vanishes in the $(u,w)$ sector and where $\Amat_v$ vanishes in the $v$ sector. The solutions of the Lyapunov equations of the two sectors, Eq.~\eqref{eq:lyapunov_main} of the main text, are
\begin{align}
V=\frac{3\bigl[\det\Amat\,V^*+\operatorname{adj}(\Amat)\,V^*\operatorname{adj}(\Amat)^{\top}\bigr]}{2N\,\det\Amat\,\operatorname{tr}\Amat},\qquad\mathrm{Var}(v)=\frac{3V_v^*}{2N\Amat_v},
\label{eq:sm_lyap_solution}
\end{align}
In $V$, the first term is regular as $\det\Amat\to0$, whereas the second term contains the singular factor $(\det\Amat)^{-1}$. For the global opinion $m=c\cdot(u,w)^{\top}$, the leading singular contribution to $\mathrm{Var}(m)=c^{\top}Vc$ is
\begin{align}
\mathrm{Var}(m)\simeq\frac{a_V}{N\det\Amat},\qquad a_V=\frac{3\,c^{\top}\operatorname{adj}(\Amat)\,V^*\operatorname{adj}(\Amat)^{\top}c}{2\operatorname{tr}\Amat},\qquad c=(2/3,1/3)^{\top},
\label{eq:sm_aV}
\end{align}
which, together with $\mathrm{Var}(v)$ of Eq.~\eqref{eq:sm_lyap_solution}, is Eq.~\eqref{eq:var_main} of the main text. The amplitude $a_V$ remains finite as $\det\Amat\to0$: one eigenvalue of $\Amat$ vanishes, and $\operatorname{tr}\Amat$ approaches the other eigenvalue, which is positive away from the BT point.

\subsection{Fluctuation exponent}

The way $\det\Amat$ and $\Amat_v$ vanish at a transition point gives the fluctuation exponent $\gamma$ of Eq.~\eqref{eq:gamma} of the main text. The first three cases of Eq.~\eqref{eq:gamma} belong to the $(u,w)$ sector, and the fourth case belongs to the $v$ sector.

\begin{figure}[t]
\centering
\includegraphics[width=0.6666666667\textwidth]{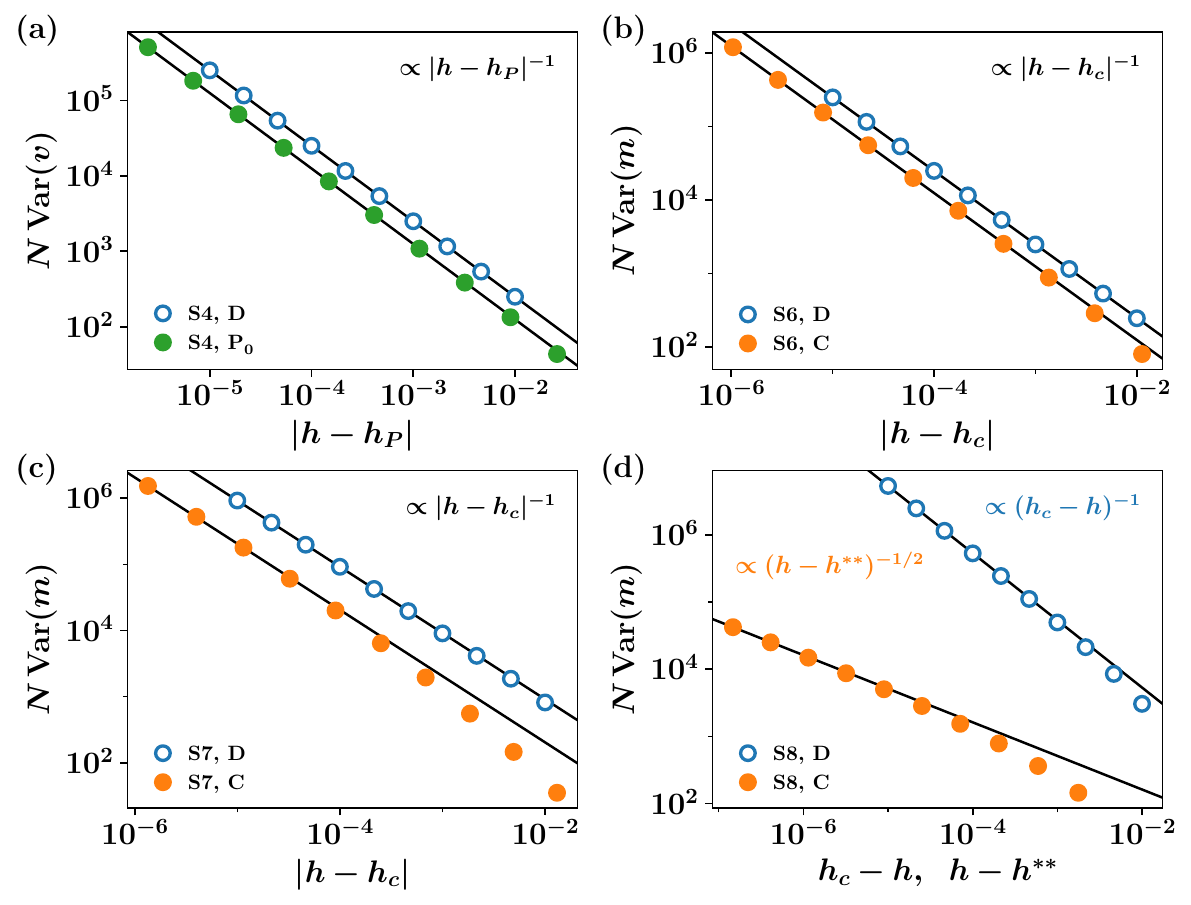}
\caption{Variance from numerical solutions of the Lyapunov equation, Eq.~\eqref{eq:sm_lyap3}, versus the distance from the transition point, on logarithmic scales, for the four cases of Eq.~\eqref{eq:gamma} of the main text. (a) Polarization transition (S4): $N\mathrm{Var}(v)$ in D and $\sta{P}_0$ versus $|h-h_P|$. (b) Continuous transition (S6) and (c) TP (S7): $N\mathrm{Var}(m)$ in D and C versus $|h-h_c|$. (d) Discontinuous transition (S8): $N\mathrm{Var}(m)$ in D versus $h_c-h$ and in C versus $h-\hsp$. The lines have the slope $-1$, except for C in (d), where the line has the slope $-1/2$.}
\label{fig:sm_gamma}
\end{figure}

In the $(u,w)$ sector, $\det\Amat$ is proportional to $dG/du$. With the right\hyph{}hand sides of Eq.~\eqref{eq:uwsector} of the main text,
\begin{align}
f_u(u,w)=-u+F(\kuu u+\kuw w),\qquad f_w(u,w)=-w+F(\kwu u+\kww w),
\label{eq:sm_fufw}
\end{align}
the drift matrix $\Amat$ and the slope of the center nullcline $f_w(u,w(u))=0$ are
\begin{align}
-\Amat=\frac{\partial(f_u,f_w)}{\partial(u,w)},\qquad\frac{dw}{du}=-\frac{\partial_uf_w}{\partial_wf_w}.
\label{eq:sm_slope}
\end{align}
Differentiating $G(u)=-f_u(u,w(u))$ gives
\begin{align}
\frac{dG}{du}=-\partial_uf_u-\partial_wf_u\frac{dw}{du}
=-\frac{\partial_uf_u\,\partial_wf_w-\partial_wf_u\,\partial_uf_w}{\partial_wf_w}
=\frac{\det\Amat}{1-F'(x_w)\kww},
\label{eq:sm_det_identity}
\end{align}
which is Eq.~\eqref{eq:detA_identity} of the main text. The prefactor $1-F'(x_w)\kww$ is positive for $\kww<\kc$.

(i) Continuous transition and TP, D and C at $h_c$: with the leading terms of Eq.~\eqref{eq:G} of the main text, the fixed points near $h_c$ give
\begin{align}
\frac{dG}{du}=\ell_1\ \ (\text{D}),\qquad-2\ell_1\ \ (\text{C, continuous transition}),\qquad-4\ell_1\ \ (\text{C, TP}).
\label{eq:dGdu}
\end{align}
Because $\ell_1\propto h_c-h$,
\begin{align}
\det\Amat\propto|h-h_c|,\qquad\gamma=1.
\label{eq:sm_gamma_i}
\end{align}

(ii) Discontinuous transition, D at $h_c$: $dG/du=\ell_1$ as in Eq.~\eqref{eq:dGdu}, so
\begin{align}
\det\Amat\propto h_c-h,\qquad\gamma=1.
\label{eq:sm_gamma_ii}
\end{align}

(iii) Discontinuous transition, C at $\hsp$: the consensus fixed point merges with an unstable fixed point at the spinodal point $(u^{**},\hsp)$, where
\begin{align}
G=0,\qquad\frac{dG}{du}=0.
\label{eq:sm_spinodal}
\end{align}
Near the spinodal point, the consensus fixed point lies at
\begin{align}
u=u^{**}+\epsilon,\qquad h=\hsp+\delta,
\label{eq:sm_eps_delta}
\end{align}
and the leading terms of $G=0$ and of $dG/du$ at the consensus fixed point are
\begin{align}
(\partial_hG)\,\delta+\frac12\frac{d^2G}{du^2}\,\epsilon^2=0,\qquad\frac{dG}{du}\bigg|_{u^{**}+\epsilon}\simeq\frac{d^2G}{du^2}\,\epsilon,
\label{eq:sm_fold}
\end{align}
with the coefficients $\partial_hG$ and $d^2G/du^2$ evaluated at the spinodal point. Because $\epsilon\propto\delta^{1/2}$,
\begin{align}
\det\Amat\propto(h-\hsp)^{1/2},\qquad\gamma=\frac12.
\label{eq:sm_gamma_iii}
\end{align}

In the $v$ sector, $\Amat_v$ of Eq.~\eqref{eq:Amat_main} of the main text is expanded around $h_P$.

(iv) Polarization transition, D and $\sta{P}_0$ at $h_P$: to leading order,
\begin{align}
\Amat_v\simeq1-\kv/\kc\ \ (\text{D}),\qquad2(\kv/\kc-1)\ \ (\sta{P}_0).
\label{eq:sm_Av}
\end{align}
Because $\kv/\kc-1\propto h-h_P$,
\begin{align}
\Amat_v\propto|h-h_P|,\qquad\gamma=1.
\label{eq:sm_gamma_iv}
\end{align}

Figure~\ref{fig:sm_gamma} shows numerical solutions of Eq.~\eqref{eq:sm_lyap3} for the four cases. Near the transition points, the variance follows straight lines of slopes $-\gamma$ on logarithmic scales.

\subsection{Fluctuation $\xi$}

The Gaussian approximation of $\xi$ in Fig.~\ref{fig:fluct} of the main text and in Fig.~\ref{fig:sm_xi} follows at each $h$ in three steps.

(i) Fixed point: the mean\hyph{}field equations (Sec.~\ref{sm:mft}), solved from the initial condition of the panel, give the stable fixed point. The LC state has no stable fixed point and therefore no Gaussian approximation.

(ii) Variance: at the stable fixed point, Eq.~\eqref{eq:sm_lyap3}, solved numerically for $N=1.5\times10^5$, and Eq.~\eqref{eq:sm_var_obs} give $\mathrm{Var}(x)$.

(iii) Fluctuation: Eq.~\eqref{eq:xi_gauss} of the main text converts $\mathrm{Var}(x)$ into $\xi$. Equation~\eqref{eq:xi_gauss} follows from the definition of $\xi$, Eq.~\eqref{eq:xi}, and the mean of $|x|$ in the two cases,
\begin{align}
\text{ordered state:}\quad\langle|x|\rangle=|\langle x\rangle|,\qquad\text{D:}\quad\langle|x|\rangle=\int_{-\infty}^{\infty}|x|\,\frac{e^{-x^2/(2\langle x^2\rangle)}}{\sqrt{2\pi\langle x^2\rangle}}\,dx=\sqrt{\frac{2\langle x^2\rangle}{\pi}},
\label{eq:sm_abs_ordered}
\end{align}
because $x$ does not change sign in an ordered state and $x$ is Gaussian with zero mean in D.

\clearpage
\newpage
\section{Langevin equation}
\label{sm:cle}
\begin{figure}[h]
\includegraphics[width=1.0\textwidth]{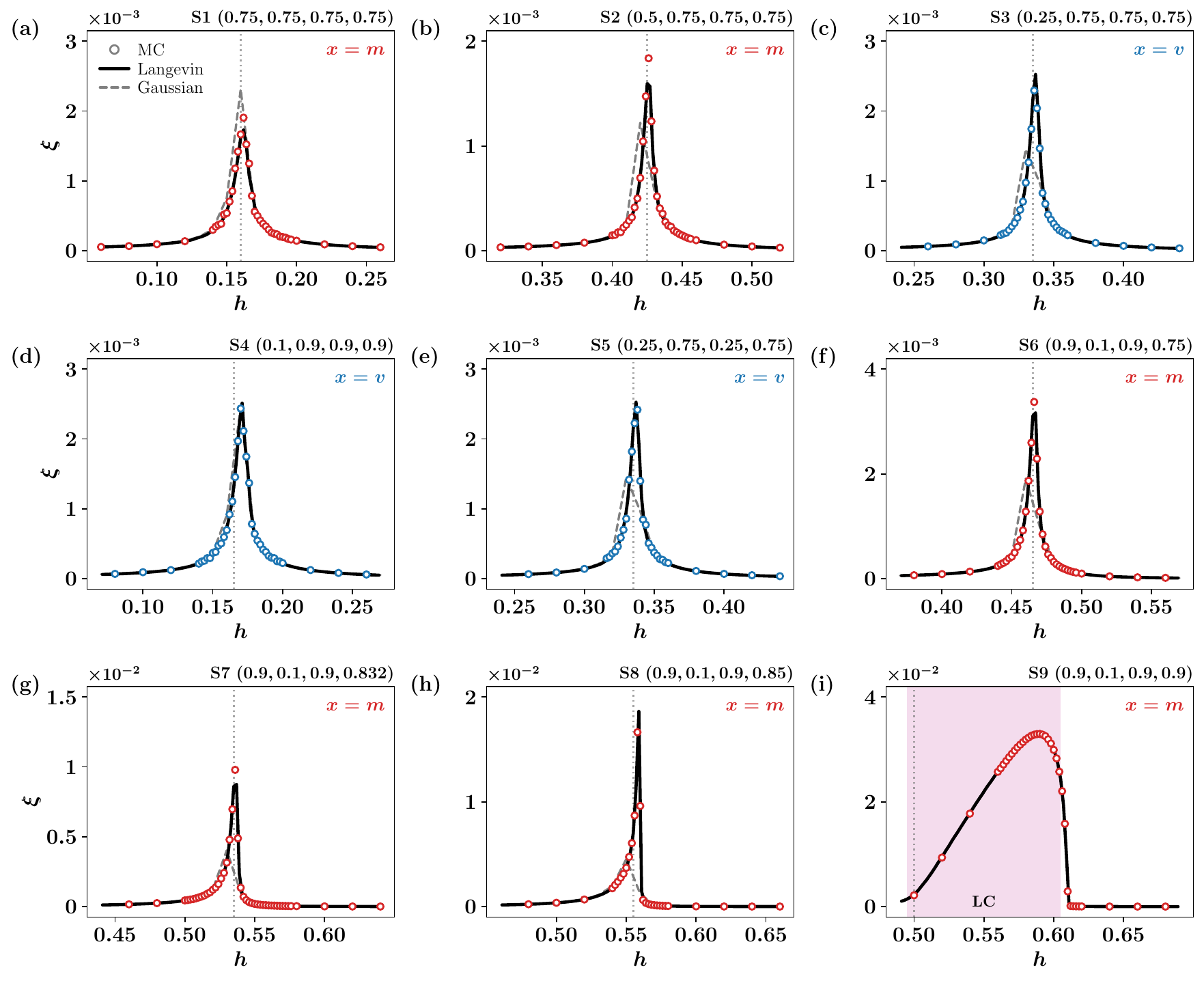}
\caption{Fluctuation $\xi$ near the transitions of (a) S1 to (i) S9, with the conventions of Fig.~\ref{fig:fluct} of the main text: $x=v$ in (c)\babelhyphen{--}(e) (polarized initial condition) and $x=m$ in the other panels (up initial condition).}
\label{fig:sm_xi}
\end{figure}

This section details the integration of Eq.~\eqref{eq:cle} of the main text and the dependence of the peak height of $\xi$ on $N$. Figure~\ref{fig:sm_xi} shows the fluctuation $\xi$ for all nine sets; Fig.~\ref{fig:fluct} of the main text shows six of the nine panels.

\subsection{Integration}

We integrate the Langevin equation by the Euler\babelhyphen{--}Maruyama method with $\Delta t=0.02$ and clip $m_g$ to $[-1,1]$. The integration starts from the up or the polarized initial condition, in the form used for the mean\hyph{}field equations (Sec.~\ref{sm:mft}).

The measurement follows the MC simulations (Sec.~\ref{sm:mc}): we average the faction opinions over each sweep and compute the moments of $x$ from the sweep averages. After a transient of $T/20$ sweeps, the measurement lasts $T$ sweeps,
\begin{align}
T=\min\bigl\{3\times10^6,\;\max\bigl\{2\times10^5,\;4\times10^3\,\tau\bigr\}\bigr\},\qquad\tau=\min\bigl\{\sqrt{n},\;1/\lambda_{\min}\bigr\},
\label{eq:sm_T}
\end{align}
where $\tau$ is the relaxation time and $\lambda_{\min}$ is the smallest real part of the eigenvalues of $\Amat_3$ [Eq.~\eqref{eq:sm_OU3_def}] at the mean\hyph{}field state reached from the initial condition.

The same random\hyph{}number stream is used for every $h$. The error of $\xi$ is estimated by the blocking method~\cite{flyvbjerg1989error}.

\subsection{Dependence of the peak height on $N$}

At the continuous transitions and at the TP, the peak height $\xi_{\max}$ decreases with $N$ as a power law~\cite{botet1982size},
\begin{align}
(u,w)\text{ sector:}\quad\xi_{\max}\propto N^{-1/2}\ \ (\text{continuous}),\quad N^{-1/3}\ \ (\text{TP}),\qquad v\text{ sector:}\quad\xi_{\max}\propto N^{-1/2}\ \ (\text{polarization}).
\label{eq:sm_fss}
\end{align}

Equation~\eqref{eq:sm_fss} follows from the one\hyph{}dimensional equations of the two sectors. Near $h_c$, eliminating the center opinion as in Sec.~\ref{sec:type} of the main text reduces the Langevin equation to an equation for $u$; near $h_P$, the $v$ sector of the Langevin equation is an equation for $v$. In both equations, the noise variance is proportional to $1/N$, and the drifts derive from the effective potentials $\mathcal{L}$ of Eq.~\eqref{eq:landscape} of the main text and $\mathcal{L}_v$,
\begin{align}
(u,w)\text{ sector:}\quad{-}G(u)=-\frac{d\mathcal{L}}{du},\qquad v\text{ sector:}\quad{-}v+F(\kv v)=-\frac{d\mathcal{L}_v}{dv},\quad\mathcal{L}_v=\frac12\Bigl(1-\frac{\kv}{\kc}\Bigr)v^2+\frac{\kv^3}{8}v^4.
\label{eq:sm_potentials}
\end{align}
To leading order, the stationary distributions of the two equations are
\begin{align}
P(u)\propto\exp\bigl[-cN\mathcal{L}(u)\bigr],\qquad P(v)\propto\exp\bigl[-c_vN\mathcal{L}_v(v)\bigr],
\label{eq:sm_Pstat}
\end{align}
with positive constants $c$ and $c_v$. At the transition points, the leading terms of the effective potentials are
\begin{align}
\mathcal{L}\propto u^4\ \ (\text{continuous}),\quad u^6\ \ (\text{TP}),\qquad\mathcal{L}_v\propto v^4\ \ (\text{polarization}),
\label{eq:sm_L_lead}
\end{align}
so the second moments of the stationary distributions scale as
\begin{align}
\langle u^2\rangle\propto N^{-1/2}\ \ (\text{continuous}),\quad N^{-1/3}\ \ (\text{TP}),\qquad\langle v^2\rangle\propto N^{-1/2}\ \ (\text{polarization}),
\label{eq:sm_width}
\end{align}
which gives Eq.~\eqref{eq:sm_fss}.

\clearpage
\newpage
\section{Monte Carlo protocol}
\label{sm:mc}
This section details the MC simulations of Sec.~\ref{sec:numerics} of the main text.

The system contains $N=1.5\times10^5$ voters, $5\times10^4$ in each faction. Updates are applied in batches of $\lfloor\sqrt N\rfloor=387$ voters: the post\hyph{}update opinions of a batch are computed from the current configuration and assigned simultaneously. One sweep contains $388$ batches, about $N$ updates. Each run, one simulation at one value of $h$, starts from the up or the polarized initial condition,
\begin{align}
\text{up:}\quad\sigma_i=+1\ \ (\text{all factions}),\qquad\text{polarized:}\quad\sigma_i=+1,\ -1,\text{ and }{\pm}1\text{ at random}\ \ (\text{factions }+,\ -,\text{ and }0),
\label{eq:sm_mc_ic}
\end{align}
which give the faction opinions of Eqs.~\eqref{eq:ic_up} and \eqref{eq:ic_pol} of the main text.

We record the faction opinions after each batch and average the faction opinions over each sweep. Each run contains $n_{\mathit{iter}}$ sweeps, including an initial transient that is discarded,
\begin{align}
\text{run:}\quad n_{\mathit{iter}}=2.56\times10^{10}/N\simeq1.7\times10^5\text{ sweeps},\qquad\text{transient:}\quad\sqrt{n_{\mathit{iter}}}\simeq413\text{ sweeps}.
\label{eq:sm_mc_run}
\end{align}
We vary $h$ over $[0,0.98]$ in steps of $0.02$ and refine the steps adaptively to $0.002$ near the maximum of $\xi$.

An independent random\hyph{}number stream is used for every run. The fluctuation $\xi$ is computed from the series of sweep averages, and the error of $\xi$ is estimated by the blocking method~\cite{flyvbjerg1989error}.

\renewcommand{\bibsection}{\section*{Supplemental References}}
\putbib[Polar_Voter_References]
\end{bibunit}

\end{document}